\documentclass[onecolumn,authoryear]{els-mrw} 

\usepackage{amsmath,amssymb,amsfonts,amsthm,makeidx,graphicx}
\usepackage{txfonts}
\usepackage{helvet}

\usepackage{multirow}
\usepackage{float}

\usepackage{hyperref}
\usepackage[nameinlink]{cleveref}

\newcommand{\nn}{\nonumber}
\newcommand{\eq}{Eq.~}

\newcommand{\fig}{Fig.~}

\newcommand{\sect}{Section~}

\newcommand{\clqcd}{\texttt{CL\kern-.25em\textsuperscript{2}QCD}}

\newcommand{\Tc}{T_\mathrm{c}}

\newcommand{\attric}{(aT)_\mathrm{tric}}
\newcommand{\atc}{(aT)_\mathrm{c}}
\newcommand{\nt}{N_\tau}

\newcommand{\nf}{N_\mathrm{f}}

\newcommand{\beq}{\begin{equation}}
\newcommand{\eeq}{\end{equation}}
\newcommand{\bea}{\begin{eqnarray}}
\newcommand{\eea}{\end{eqnarray}}
\newcommand{\Tr}{{\rm Tr}}

\newcommand{\ex}{{\rm e}}

\def\bfx{{\bf x}}

\def\lsi{\raise0.3ex\hbox{$<$\kern-0.75em\raise-1.1ex\hbox{$\sim$}}}
\def\gsi{\raise0.3ex\hbox{$>$\kern-0.75em\raise-1.1ex\hbox{$\sim$}}}

\newcommand{\order}[2][]{\mathcal{O}#1(#2#1)}

\begin{document}

\chapter{The thermal QCD transition as a function of quark masses }\label{chap1}

\author[1]{Owe Philipsen}%


\address[1]{\orgname{Institute for Theoretical Physics}, \orgdiv{Goethe-University Frankfurt am Main}, \orgaddress{Max-von-Laue-Str.1, 60483 Frankfurt am Main, Germany}}

\articletag{Chapter Article tagline: update of previous edition,, reprint..}

\maketitle

\begin{abstract}[Abstract]
When hadronic matter is heated and/or compressed, its properties and dynamics change according to the effective 
realisation of the approximate global symmetries of QCD. 
The corresponding phase diagram in temperature and baryo-chemical potential specifies under which conditions
such changes take place, and whether they proceed via phase transitions.       
Exact global symmetries exist in the opposite limits of either massless or static quarks only, 
where non-analytic phase transitions must occur associated with their spontaneous breaking or restoration.   
Theoretical determinations of the QCD phase structure for variable quark masses can interpolate between these situations, and thus
infer how physical QCD is related to and influenced by them. For QCD with $\nf=2+1$ flavours, the order of the thermal transition at zero baryon density
is often  represented in a so-called Columbia plot as a function of degenerate $u,d$- and an independent $s$-quark mass,  
each ranging from zero to infinity. Once this is established, the 
influence of chemical potential can be studied as well.
After an introduction to the relation between phase diagrams and the Columbia plot, and the difficulties with reliable theoretical determinations, 
the current state of knowledge is reviewed.
\end{abstract}

\begin{keywords}
Center symmetry, Chiral symmetry, Columbia plot, Deconfinement, Lattice QCD at finite temperature, QCD phase diagram
\end{keywords}

\section*{Key points}

\begin{itemize}
\item QCD has exact global chiral and center symmetries in the limits of zero and infinite quark mass, respectively 
\item In both limits non-analytic phase transitions exist, associated with chiral symmetry restoration and deconfinement, respectively 
\item For physical quark masses, both symmetries are explicitly broken, the QCD thermal transition is an analytic crossover 
\item Determination of phase transitions requires non-perturbative methods
\item The state-of-the-art Columbia plot exhibits a region of first-order deconfinement transitions
for QCD with only heavy quarks, and a second-order chiral transition for strictly massless $u,d$-quarks, independent of the
$s$-quark mass; all other configurations show crossover  
\item Inclusion of imaginary baryo-chemical potential leads to the same qualitative picture, the case of real chemical potential remains open 
 \end{itemize}

\section{Introduction}\label{sec:intro}

Quantum Chromodynamics, the fundamental theory describing strongly interacting matter within the Standard Model of particle physics,
is characterised by confinement of its elementary constituents, the quarks and gluons, into hadrons, and the spontaneous breaking  
of an approximate chiral symmetry to a subgroup,
with many observable consequences for the spectrum of hadrons and their interactions. 
Some prominent examples are the near-exact isospin symmetry, the smallness of the pion masses compared to those of other hadrons, and the lack of 
near-degenerate parity partners of both baryons and mesons.  In nature chiral symmetry
is also broken explicitly by non-vanishing light-quark masses. Because of the smallness of the $u$- and $d$-quark
masses, this explicit breaking can be considered as a small perturbation of the massless case, i.e.~the chiral limit, which is therefore
of fundamental interest. 
This is formalised by chiral perturbation theory, a highly successful low-energy effective theory constructed 
by employing exact chiral symmetry and its spontaneous breaking, 
while the small symmetry violations due to the $u,d$-quark masses are taken into account perturbatively. For early or recent introductions, see~\cite{Gasser:1983yg,Meissner:2024ona}.
By contrast, the confinement problem and its relation to symmetries is much more elusive, as outlined in~\cite{Greensite:2011zz}. 
A mathematically sharp criterion for confinement exists only for the theory with static (i.e.~infinite mass) quarks,
whose symmetry properties at finite temperature are related to the global center of the colour gauge group. 
However, this criterion breaks down in the presence of light quarks, even in vacuum.

At high temperature and/or baryon  density, chiral symmetry is expected to be restored, similar to what 
happens with a ferro-magnet due to the randomising effect of temperature. On the other hand, the 
center symmetry of QCD with static quarks gets spontaneously broken at sufficiently high temperatures.
An immediate question then is whether there are phase transitions between regions of different (approximate) symmetry, 
and what their order is, or,  in the case of second-order transitions, their universality class. In the temperature 
direction at zero density, 
we know today that chiral symmetry changes at temperatures around $T\sim 160$ MeV, whereas in the 
direction of baryon chemical potential various low-energy models predict this to happen 
around  $\mu\sim 1$ GeV, as discussed in~\cite{Halasz:1998qr,Rajagopal:2000wf}.  
In analogy to the vacuum situation, it is then reasonable to expect the phase diagram of physical QCD to be 
related by a small distortion to that of QCD in the chiral limit, i.e.~with massless $u,d$-quarks, which is therefore
of central interest.  

At energy scales below a few GeV,  QCD is strongly interacting, and non-perturbative methods are required for reliable
results. Only in the last decade have lattice QCD, on which this account will be mainly based, 
functional renormalisation group methods and solutions of Dyson-Schwinger equations reached a level
of refinement that suggests we are finally converging to the correct answers regarding the 
order of the QCD thermal transition in the static and chiral limits. This allows us to interpolate between these extreme cases, 
thus embedding and understanding the physical point. 
At finite baryon density, lattice
simulations fail because a severe fermionic sign problem prohibits importance sampling. This obstacle afflicts all 
systems with a particle-hole (or particle 
anti-particle) symmetry, for introductions see \cite{Gattringer:2010zz,Philipsen:2010gj,Aarts:2015tyj}. 
While analytic functional methods evade this issue, they have to deal with new multi-particle
interaction channels going active at finite density.  

The importance of the chiral limit as well as the difficulties at finite density have long since motivated studies of QCD away from
the physical point, in order to understand how the thermal transition is influenced by the number of quark flavours, their masses or imaginary
chemical potential, which does not have a sign problem. Besides giving insight into the interplay of symmetries and
their underlying dynamics in controlled situiations, such investigations are beginning to produce phenomenologically
relevant constraints on the physical QCD phase diagram. 
Altogether, the lattice and functional methods are consistent for densities up to $\mu_B\sim 450$ MeV, while 
fully controlled  non-perturbative information for higher densities is not yet available,   

For a long time it was believed that the chiral and confining properties of QCD change across the same thermal transition.  
As of the last few 
years, a growing number of lattice simulations sees actually \textit{two} 
transitions in the temperature direction, based on differerent observables such as
an emergent chiral spin symmetry as in~\cite{Rohrhofer:2019qwq,Chiu:2023hnm,Aoki:2025mue}, scaling of the spectrum of the Dirac operator in~\cite{Alexandru:2019gdm}, 
colour-magnetic monopoles in~\cite{Cardinali:2021mfh} or 
center vortices in~\cite{Mickley:2024vkm}, with the first transition observed to be chirally restoring and the second expected to be deconfining. 
However, it is not yet understood how these different observables are related amongst each other, nor how the picture changes as a function of 
quark masses. 
The thermal transition referred to in this review is always
 the first transition encountered
as temperature is raised from the vacuum, independent of the quark mass configuration.
This article
is intended as an introduction to the problem and a non-technical overview of the state of the art for readers not familiar with the details, 
which can be found in the references. 

\section{Symmetries of QCD associated with the thermal transition}

For a thermal quantum field theory the grand canonical partition function can be represented as a functional integral
using an action with compactified euclidean time, as described in the textbooks~\cite{Kapusta:2006pm,Bellac:2011kqa}.
Specifically, for QCD with $Q_f$ denoting the conserved quark number (=1/3 of baryon number) for the flavour $f$, we have
\beq  
Z(V,{\mu_f},T;g,{m_f})=\Tr \left(\ex^{-(H-\mu_f  {Q_f})/T}\right)=
\int DA \,D\bar{\psi}\,D\psi \; \ex^{-S_g[A_\mu]} \,\ex^{-S_f[\bar{\psi},\psi,A_\mu]},
\label{part}
\eeq
where the trace is over a complete set of quantum mechanical states, and the Euclidean gauge and fermion actions are, 
\bea
S_g[A_\mu]&=& \int\limits_0^{\beta} d\tau \int\limits_V d^3x \;
\frac{1}{2} {\rm Tr}\; F_{\mu\nu}(x) F_{\mu\nu}(x), \label{eq:lag} \\
S_f[\bar{\psi},\psi,A_\mu]&=& \int\limits_0^{\beta} d\tau \int\limits_V d^3x \;
 \sum_{f=1}^{\nf} \bar{\psi}_f(x) \left( \gamma_\mu
D_\mu(x)+ m_f- \mu_f \gamma_0 \right) \psi_f(x) .
\label{eq:lag2}
\eea
Here $\beta=1/T$ denotes the inverse temperature,
the index $f$ labels the different quark flavours and $\mu_f=\mu$ their chemical potential, which we choose equal for all of them.
The covariant derivative contains the gauge coupling $g$,
\bea
D_\mu(x)&=&\partial_\mu-igA_\mu(x),\quad A_\mu(x)=T^aA_\mu^a(x), \quad a=1,\ldots 8,\nn\\
F_{\mu\nu}(x)&=&\frac{i}{g}[D_\mu(x),D_\nu(x)]\;.
\eea
The thermodynamic limit is obtained by sending the spatial three-volume $V\rightarrow \infty$.
The difference to the Euclidean path integral at $T=0$ is that the temporal direction is compactified
and kept finite, with compactification radius given by the inverse temperature, $1/T$.
Boson and fermion fields 
satisfy periodic and anti-periodic boundary conditions in the temporal
direction, respectively,
\beq
A_\mu(\tau,\bfx)=A_\mu\Big(\tau+\beta,\bfx\Big),\qquad
\psi_f(\tau,\bfx)=-\psi_f\Big(\tau+\beta,\bfx\Big)\;,
\label{eq:bc}
\eeq
which ensures Bose/Einstein statistics for bosons and Fermi statistics for fermions.
Clearly, the  functional integral for vacuum QCD on infinite four-volume is 
smoothly recovered by the limit $T\rightarrow 0$.

Phase transitions are usually caused by a change of symmetry of a physical system under variation of some external
control parameter, in our case temperature $T$ and chemical potential for baryon number, $\mu_B=3\mu$.
In this section, we briefly sketch the symmetries relevant for the thermal QCD transition.

\subsection{Chiral symmetry in the limit of massless quarks}

The QCD Lagrangian is clearly invariant under multiplication of all quark spinors with a phase factor, i.e.~a $U(1)_B$ 
transformation resulting in a conserved Noether current,
\beq
 \psi'_f(x) = e^{-i\frac{B}{3}\alpha}\psi_f(x), \quad \Rightarrow \quad 
 j^\mu(x) =\sum \limits_f \, \bar{\psi}_f(x) \,\gamma^\mu \, \psi_f(x).
\eeq
This global symmetry is exact for arbitrary values of the quark masses, and the generator $B$ is identified with baryon number. 
Depending on the quark mass values 
for the different flavours, various additional global symmetries may be realised.  
If there are $\nf^d$ mass-degenerate quark flavours, these become indistinguishable and can be put into
multiplets that mix under an associated flavour rotation, resulting in a conserved vector current, 
\beq
\psi_{f'} = U_{f'f} \psi_f,\qquad U=e^{-i\theta^a T^a} \in \, SU(\nf^d)_V, \quad \Rightarrow \quad 
j^a_\mu(x) = \sum \limits_{f,f'}\, \bar{\psi}_f (x) \,\gamma_\mu \,T^a_{ff'} \, \psi_{f'}(x),\quad a=1,\ldots,(\nf^d)^2-1.
\eeq
If there are massless flavours, $m_f=0$, their associated kinetic terms are invariant under multiplication with
an axial phase, i.e.~a $U(1)_A$ transformation leading to a classically conserved axial current,
\beq
 \psi'_f(x) = e^{-i\alpha \gamma_5}\psi_f(x), \quad \Rightarrow \quad 
 j_{5,\mu}(x) = \bar{\psi}(x) \,\gamma_\mu\gamma_5 \,\psi(x).
\eeq 
If there are several massless flavours, they are also mass-degenerate and there is an associated
axial mixing between them in flavour space, leading to a conserved axial vector current.
\beq
\psi_{f'} = U_{f'f} \psi_f,\qquad U=e^{-i\theta^a T^a\gamma_5} \in \, SU(N^d_f), \quad \Rightarrow \quad 
j^{a}_{5,\mu}(x) = \sum \limits_{f,f'}\, \bar{\psi}_f(x) \, \gamma_\mu \gamma_5\, (T^a)_{ff'}\; \psi_{f'}(x).
\eeq
The Noether theorem applies to symmetries of classical field theories, whereas establishing a symmetry for a quantum field theory
takes additional steps, see e.g.~\cite{Itzykson:1980rh}. Among the listed transformations, the $U(1)_A$ symmetry 
of the Lagrangian is special in that it does \textit{not} extend to the quantised theory, where it is broken explicitly
by specific loop diagrams representing the chiral or Adler-Bell-Jackiw anomaly, see~\cite{Itzykson:1980rh}.  Considering QCD with $\nf^d$ degenerate, massless quark flavours,
the full quantum theory then has a global symmetry 
$
SU(\nf^d)_V\times SU(\nf^d)_A\times U(1)_B.
$
The chiral part of this symmetry gets spontaneously broken to the vectorial subgroup, representing isospin, which is respected by the QCD vacuum
for degenerate $u,d$-quarks,
\beq
SU(\nf^d)_V\times SU(\nf^d)_A \longrightarrow SU(\nf^d)_V.
\eeq
This spontaneoys symmetry breaking results in the non-degeneracy of parity partners and 
$\nf^d$ massless Goldstone bosons in the spectrum of the theory, c.f.~\cite{Itzykson:1980rh}. 
When the quarks are degenerate but have non-vanishhing masses,
the axial symmetry is broken explicitly, while the vector symmetry remains, just as in the case of spontaneous symmetry breaking.
In the chiral limit, the local order parameter signalling
the realisation of the symmetry in the ground state, analogous to the magnetisation in a ferromagnet,  is the chiral condensate, with
expectation value
\beq
\langle \bar{\psi}_f(x)\psi_f(x)\rangle \quad \left\{
\begin{array}{ll}
=0 & \mbox{in the symmetric (disordered) phase} \\
\neq 0 & \mbox{in the broken (ordered) phase}
\end{array}
\right.
\;.
\eeq
When temperature is switched on and raised, it will increasingly disorder the system and eventually lead to a transition to the symmetric situation, similarly as in 
a ferromagnet. Fpr non-zero quark masses, on the other hand, the chiral condensate is always non-zero, but changes between small and large values as
temperature is increased.

\subsection{Center symmetry in the limit of static quarks \label{sec:center}}

Another symmetry important for the thermal physics of QCD arises in the opposite limit of infinitely heavy quarks,
where the dynamics is entirely due to the gauge fields, i.e.~the 
action \eq~(\ref{eq:lag}). By construction, the pure gauge theory is invariant under gauge transformations with 
elements from the colour group
\beq
A'_{\mu}(x)=\frac{i}{g}U(x)D_{\mu}(x)U^{-1}(x),\quad U(x)\in SU(3).
\eeq
Because the transformation matrices $U(x)$ become part of the gauge field, one expects them
to be periodic in euclidean time as well, $U(\tau+\beta,\mathbf{x})=U(\tau,\mathbf{x})$.
However, with the compactified time direction, the euclidean action is actually unaffected by a larger class of
gauge transformations, satisfying the less restrictive boundary condition
\beq
U(\tau+\beta,\mathbf{x})=h U(\tau,\mathbf{x}), \quad h\in SU(3),
\eeq
where $h$ represents a constant matrix from the group. 
Such a $U(x)$ does not go into itself when winding around the torus once, but picks up a so-called twist factor $h$, and thus
is topologically non-trivial (it cannot be brought to unity by a continuous change of the transformation parameters). 
The boundary condition for a transformed
gauge field across the temporal boundary then is 
\beq
A'_\mu(\tau+\beta,\bfx)=h \; A'_\mu(\tau,\bfx) \; h^{-1}.
\eeq
 Choosing $U(x)=1$, this is consistent with the original boundary condition \eq~(\ref{eq:bc}) for all $h$ 
 proportional to the unit matrix, which commute with all other group elements and form the center of the group,
\beq
h=z\mathbf{1} \in Z(3),\quad z=\exp i\frac{2\pi n}{3},\quad n=0,1,2.
\eeq
Hence the finite temperature partition function of the $SU(3)$ pure gauge theory displays a $Z(3)$ center symmetry. 

Since the center symmetry is related to non-trivial gauge transformations winding through
the temporal boundary, gauge invariant observables can only be sensitive to it if 
they wind too. Such an observable is
a Wilson line in the temporal direction closing onto itself, a Polyakov loop, 
\beq
L(\bfx)=\Tr \,W(\bfx) = \Tr\, P \,\exp\Big [ig\int_0^\beta d\tau\;A_0(\tau,\bfx)\Big ],
\eeq 
with the path ordering operator $P$ and a trace in colour space.
Under gauge transformations,
\bea
 L'(\bfx)&=&\Tr \,U(0,\bfx)\,W(\bfx\,U^{-1}(\beta,\bfx)=\Tr \,U(0,\bfx)\,W(\bfx)\,U^{-1}(0,\bfx)\;h^{-1}\;.
\eea
The Polyakov loop is gauge invariant under topologically trivial gauge
transformations, while it picks up a center element when transformed with a winding transformation, $h\neq \mathbf{1}$,
\beq
L'=z^*L\;.
\label{polyz}
\eeq

The Polyakov loop emerges naturally in the QCD path integral to leading order in an expansion in 
inverse quark masses,  $1/m_f$, physically it corresponds to a static quark propagator.
For 
example, the partition function for a pure gauge theory with a static quark sitting at $\bfx$ was in~\cite{McLerran:1981pb}
shown to be
\beq
Z_Q=\int DU\; L(\bfx)\;\ex^{-S_g[U]}\;.
\label{zq}
\eeq
Hence,
\beq
\langle  L\rangle = \frac{1}{Z}\int DU \; L \; \ex^{-S_g}=\frac{Z_Q}{Z}=\ex^{-(F_Q-F_0)/T}\;,
\eeq
and the expectation value of the Polyakov loop gives the free energy difference between a 
Yang-Mills plasma
with and without the static quark. From this we can immediately infer two limiting cases:
For $T\rightarrow 0$ Yang-Mills theory is confining and it would cost infinite energy to remove the quark
to infinity, i.e.~$F_Q=\infty$ and therefore $\langle L \rangle =0$.
On the other hand, $T\rightarrow \infty$ corresponds to an asymptotically free theory, $g\rightarrow 0$, for which 
$\langle L\rangle \rightarrow \Tr {\bf 1}z$. 
A non-zero expectation value is no longer invariant under center transformations and  signals the
spontaneous breaking of center symmetry.

When dynamical quarks are present, the situation is different. This is because
fermions transform in the fundamental representation under gauge transformations, and therefore
pick up only one twist factor across a temporal boundary,
\beq
\psi'(x)=U(x)\psi(x),\quad \psi'(\tau+\beta,\mathbf{x})=-h\psi'(\tau,\mathbf{x}).
\eeq
The only way this is consistent with the boundary conditions \eq(\ref{eq:bc}) is the trivial choice $h=1$.
Thus dynamical fermions break the center symmetry explicitly,
i.e.~the symmetry-breaking field is $\sim 1/m_f$.

\subsection{QCD with physical quark masses}

In nature, the light quarks have masses of 
\beq
m_u\approx 2 \; \mathrm{MeV}, \quad m_d\approx 5\; \mathrm{MeV}, \quad m_s\approx 100 \;\mathrm{MeV},
\eeq
whereas the masses of the heavy $c,b,t$-quarks are all larger than $\sim 1.2$ GeV. Since the thermal
transition in QCD is known to happen around $T\sim 160$ MeV, we can safely neglect the heavy quarks, wich are not yet thermally excited
at these temperature of interest. Their sole effect will be a small correction of numerical values for all thermodynamical quantities
of interest once these are known to sufficient precision. On the other hand, while  the light quark masses $m_{u,d}$ are neither zero nor exactly degenerate, their
values and splittings are small compared to the lightest 
hadrons not related to spontaneous symmetry breaking, i.e.~the rho meson with $m_\rho\approx 780$ MeV,
\beq
\frac{m_d-m_u}{m_\rho}\approx 0.004,\quad \frac{m_d}{m_\rho}\approx 0.006,
\eeq
whereas the strange quark mass is already over 10\% of $m_\rho$. Given these numbers, we appreciate that
QCD has an \textit{approximate} $SU(2)_V\times SU(2)_A$ chiral symmetry, whose spontaneous breaking to
the isospin symmetry $SU(2)_V=SU(2)_\mathrm{iso}$ produces three pseudo-Goldstone bosons, the pions.
Lattice simulations of the light hadron spectrum can be done for varying quark masses and fully confirm  an 
early central result of chiral perturbation theory, namely the Gell-Mann Oakes Renner 
relation, c.f.~\cite{Gell-Mann:1968hlm},
\beq
m_\pi^2 \propto (m_u + m_d).
\eeq
This verifies that physical QCD may indeed be seen as a small distortion from the situation with two massless quarks,
with the pions becoming proper Goldstone bosons in the limit $m_{u,d}\rightarrow 0$. 
The same logic can be applied varying 
the strange quark mass down to zero. In this case the flavour symmetry-breaking pattern would be 
$SU(3)_V\times SU(3)_A\rightarrow SU(3)_V $ and the kaons and the eta meson would join the pions as 
altogether eight Goldstone bosons. Clearly, in nature the $SU(3)$-flavour symmetry is very rough at best, while
isospin symmetry and the $SU(2)_V\times SU(2)_A$ chiral symmetry represent good approximations. 
This motivates lattice studies of the thermodynamics of $\nf=2+1$ QCD, where the $u$- and $d$-quarks are treated
as degenerate and tuned to reproduce the physical pion mass, and a strange quark tuned to reproduce the kaon
mass.

Regarding the center symmetry, similar considerations do not apply. 
Since the symmetry breaking field in this case is $\sim m_f^{-1}$, and because the light quark masses are so small,
center symmetry is explicitly and strongly broken already in vacuum, so
the physical point cannot be regarded as a small distortion from the static limit. In particular, for QCD with $N_f=2+1$ light quarks,
the Polyakov loop cannot be viewed as an approximate propagator of a quark contained in the action, 
but represents an external static colour source. 
Physically, the colour flux emanating from this source is screened by creation of light quark anti-quark pairs
already in vacuum. As temperature rises, pair creation increases and with it the screening of the static source, leading to
a rising $\langle L \rangle$. However, this contains no information about whether light quarks are confined into hadrons or deconfined.
This situation is similar to that of the Wilson loop in vacuum, whose decay with an area law is the criterion for confinement in 
a pure gauge theory. In the presence of dynamical fermions, it displays a perimeter law because of string breaking, see e.g.~\cite{Gattringer:2010zz}, 
so the static sources get screened even though light quarks are confined.

To summarise, physical QCD has finite quark masses for all quarks, and hence breaks both chiral and center symmetry 
explicitly. As a consequence, both the chiral condensate and the Polyakov loop can
never be zero and thus do not correspond to order parameters in the strict sense of a symmetry-driven
phase transition.  Nevertheless, their relative change between small and large serves well to detect changes
in the dynamics of the system as temperature is varied. This provides already one important conclusion regarding 
phase transitions in physical QCD: the regions with approximate chiral or center symmetry and those with broken
symmetries must be analytically connected. This does not exclude first-order phase 
transitions terminating in critical points, but nor are any phase transitions required by symmetry reasons. 
Indeed, lattice simulations of $\nf=2+1$ QCD with quark masses tuned to physical values find a smooth
analytic crossover in the $T$-direction in the continuum limit,~\cite{Aoki:2006we}.

\subsection{The QCD phase diagram as a function of quark masses}

\begin{figure}[t]
\centering
\includegraphics[width=.7\textwidth]{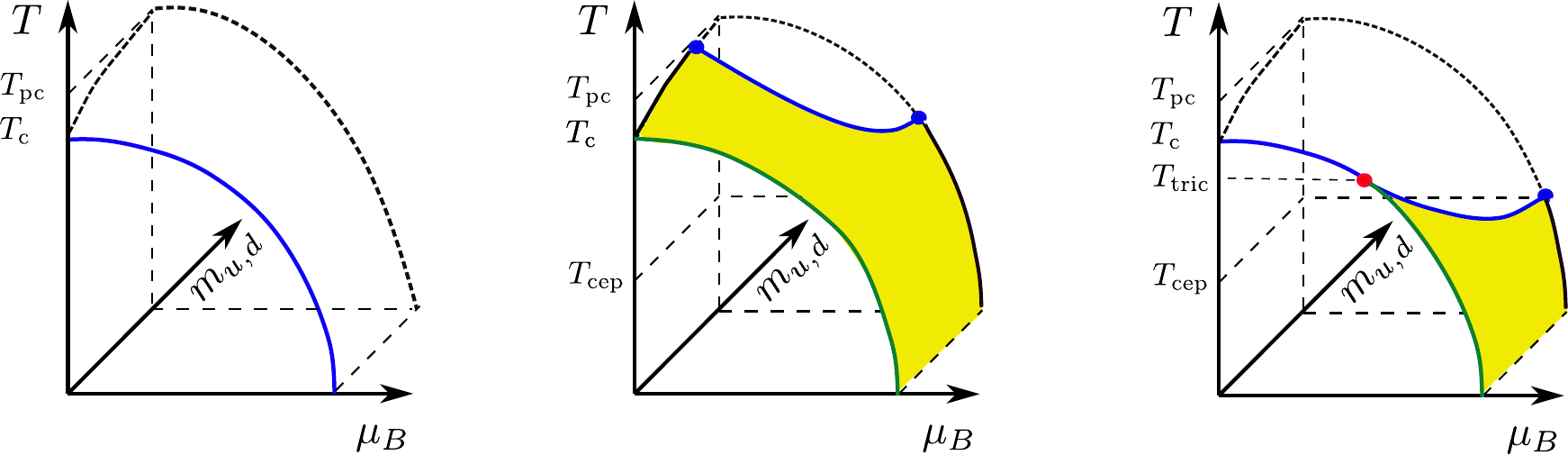}
\put(-290,-8){(a)}
\put(-170,-8){(b)}
\put(-50,-8){(c)}
\hspace*{1cm}
\includegraphics[width=.2\textwidth]{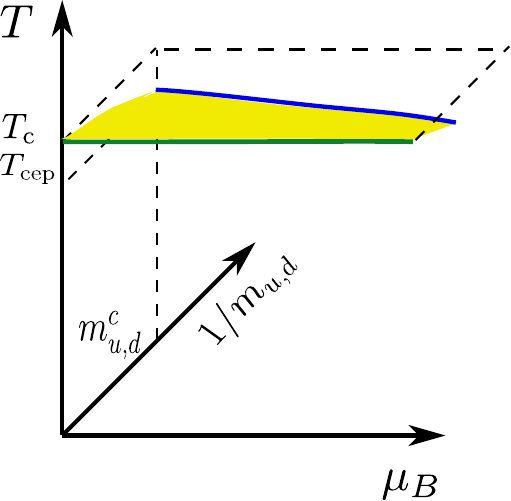}
\put(-50,-8){(d)}
\vspace*{2mm}
\caption[]{Schematic QCD phase diagram based on symmetry considerations alone. (a)-(c) are possible options near the chiral limit, $m_{u,d}=0$. The situation near the static quark mass limit $m_{u,d}=\infty$ is shown in (d).  Modified from~\cite{Philipsen:2021qji}.
}
\label{fig:chpd}
\end{figure}
The discussion of QCD symmetries illustrates that the QCD phase diagram as a function of $T$ and $\mu_B$
will look quite different for different choices of quark mass values. To be definite, let us consider as an example
the theory with only $\nf=2$ mass-degenerate flavours. In the limit of zero quark masses, there is an exact
chiral symmetry which gets spontaneously broken in vacuum, leading to a non-vanishing chiral condensate.
In this case the restoration of chiral symmetry in a region with vanishing chiral condensate is only possible
via a non-analytic phase transition, which must completely separate the two regions, as in the three scenarios
shown in Fig.~\ref{fig:chpd} (a)-(c).  
What is not clear from this qualitative argument alone is of course the shape of the transition line 
and the order of the transition, which could in principle be entirely of first or second order. 

The most popular version,  \fig\ref{fig:chpd} (c)
with a first-order transition in the density direction and a second-order transition in the temperature direction,
is based on expectations from effective models, such as Nambu-Jona-Lasinio, Gross-Neveu and sigma models, which 
have their merits in describing various aspects of low energy hadron physics in vacuum. Controlled QCD calculations
along the $\mu_B$-axis are missing to date.
If indeed at $T=0$ there is a first-order chiral phase transition, 
there must be a tricritical point marking
the change between first-order and second-order behaviour. This is because any first-order transition in the chiral limit 
actually represents a triple point, i.e.~a three-phase coexistence with $\langle \bar{\psi}\psi\rangle =0$ and $\pm\langle \bar{\psi}\psi\rangle \neq 0$, 
on account of chiral symmetry. 
Once the latent heat along a triple line diminishes to zero, there is a tricritical point. \cite{Stephanov:1998dy} pointed out that 
such a tricitical point in the chiral limit could in principle 
have an influence on physical QCD
if the light quark masses happen to be in the scaling window of the tricritical point. 
The qualitative relation between the phase diagram in the chiral limit of the light quarks and their physical values
has been worked out some time ago by mean field methods, see~\cite{Halasz:1998qr} and~\cite{Hatta:2002sj}.
At finite quark masses chiral symmetry is broken explicitly, the~second-order line turns into crossover 
and the first-order transition weakens to disappear
in a $Z(2)$-critical line, which emanates from the tricritical point by tricritical scaling (for a very general review of tricritical phenomena, see~\cite{lawrie}), 
\bea
\mu_B^c(m_{u,d})&=&\mu _B^\mathrm{tric}+A \; m_{u,d}^{2/5}+O(m_{u,d}^{4/5}),\nn \\
T_c(m_{u,d})&=&T^\mathrm{tric}+B \; m_{u,d}^{2/5}+O(m_{u,d}^{4/5})\;.
\eea
This implies an ordering of the critical temperatures which can be exploited to bound the location of a possible critical endpoint,
\beq
T_c(m_{u,d}=0,\mu_B=0)>T_ \mathrm{tric}(m_{u,d}=0,\mu_B^\mathrm{tric})>T_\mathrm{cep}(m_{u,d}^\mathrm{phys},\mu_B^\mathrm{cep})\;.
\label{eq:t-order}
\eeq
Note that the upper critical dimension for tricritical points is three, so that mean-field analyses receive only logarithmic corrections
and thus may be expected to hold in the vicinity of tricritical points, c.f.~\cite{lawrie}. 
It is now obvious that the order of the chiral phase transition in the limit of massless quarks
decisively constrains the physical phase diagram.

In the opposite limit of the theory with infinitely massive quarks, the quark determinant gets quenched to
a constant and the dynamics reduces to that of the pure gauge theory, where there is a deconfinement
transition associated with center symmetry breaking. This case has been accessible to lattice simulations 
for a long time, and a first-order transition was found in the continuum limit by~\cite{Boyd:1996bx}. Since static
quarks do not participate in the dynamics, this first-order deconfinement transition extends as a horizontal line 
into the chemical potential direction, as sketched in \fig\ref{fig:chpd} (d). 

Since the symmetry-breaking fields for chiral and center symmetry are $m_f, m_f^{-1}$, respectively, the smallness of the light quark masses
and the success of chiral perturbation theory in vacuum suggests that the physical point is rather close to the chiral limit and its symmetries, but
rather far from the static limit and its symmetries.   
Since quark masses can be tuned arbitrarily in theoretical calculations, it is illuminating to interpolate between the two extremes governed by
exact symmetries, and see how the physical point is influenced by these cases.

\subsection{Calculational methods \label{sec:method}}

It is important to stress that,
in order to locate phase transitions and determine their order reliably, non-perturbative methods are mandatory. This is because even weakly 
coupled systems are strongly correlated in the vicinity of phase transitions, whose non-analyticities cannot be captured by
truncated series expansions. Mean-field analyses in four dimensions are known to break down near second-order transitions, and there are many known 
cases where the order of phase transitions changes once fluctuations are taken into account, see e.g.~\cite{Goldenfeld:1992qy}.  
On top of these difficulties, QCD is strongly coupled
on the temperature and density scales of interest, even away from phase transitions. This leaves three approaches: \vskip0.1cm
\begin{itemize}
\item \textbf{Lattice QCD}\\
Most results covered here come from lattice QCD and have been collected in the more technical earlier review~\cite{Philipsen:2021qji}. 
In this approach the quantum field theory is reformulated on a discrete space-time lattice in a finite volume, which can then be simulated
numerically by Monte Carlo methods, for introductions see~\cite{Montvay:1994cy,Gattringer:2010zz}. 
In the lattice version of the QCD action \eq(\ref{eq:lag},\ref{eq:lag2}), the inverse temperature is given by the lattice spacing times
the number of time slices, $T^{-1}=a\nt$. This means that for a fixed physical temperature the continuum limit is approached
by increasing $\nt$.
For many observables in vacuum QCD, specifically the low lying hadron spectrum and decay constants,
all systematic errors associated with finite volumes and lattice spacings are quantitatively controlled and can be removed entirely by
appropriate extrapolations. Thermodynamics, and in particular phase transitions, are much more difficult because of
the larger parameter space with external control parameters and because of the fact that non-analytic phase transitions
cannot happen in a finite volume. This necessitates simulation-expensive finite size scaling analyses of the distribution of the order parameter 
on sequences of sufficiently large and increasing volumes. Moreover, simulations of second-order phase transitions are hampered by critical slowing down.
For these reasons,
many phase transition studies are not yet continuum extrapolated.   

The most problematic lattice artefacts in the present context are those afflicting chiral fermions, which are impossible
to put on a lattice maintaining locality without artificial doubler degrees of freedom, as proved in~\cite{Nielsen:1981hk}. 
This implies severe caveats for any investigation of chiral symmetry breaking or restoration.
\begin{itemize}
\item[i)] In the Wilson formulation doublers are removed by giving them mass terms $\sim a^{-1}$, so they decouple in the continuum limit. However, for~any finite lattice spacing chiral symmetry is broken completely by these terms.
\item[ii)] The staggered formulation distributes spin and flavour degrees of freedom to different lattice sites, which 
reduces the number of doublers. 
The remaining ones are removed by taking an appropriate root of the fermion determinant,
which is rigorously valid only in the continuum, introducing another source of systematic error. 
In~this formulation the original chiral symmetry is reduced
from $SU(2)_V\times SU(2)_A\rightarrow O(2)$.
\item[iii)] Domain wall or overlap fermion formulations feature a lattice version of full chiral symmetry 
and may eventually supersede the previous formulations. However, currently they are vastly more expensive to simulate.
\end{itemize}   
For the predominantly used Wilson and staggered discretisations it is mandatory to be close enough to the continuum limit to remove
lattice artefacts, and only then approach the chiral limit. The historical evolution of the Columbia plot to be discussed below illustrates 
precisely this requirement. 

Even if lattices can be made fine enough and all limits can be taken in the right order, there remain two unsolved obstacles. Firstly, massless
fermions cannot be simulated because the Dirac operator is not invertible in this case, and the simulation cost rises exponentially
as the chiral limit is approached. Secondly, in the presence of chemical potential for quark or baryon number the quark determinant becomes
complex and the integrand of the partition function strongly oscillatory, which prohibits importance sampling, c.f.~\cite{Gattringer:2010zz}. 
Monte Carlo simulations at finite baryon density are therefore impossible. \vskip0.1cm     

\item \textbf{Functional methods}\\
The path integral formulation of quantum field theories offers additional non-perturbative methods for their analysis,
which are based on exact relations derived by analytic manipulations of the full functional integral. Each quantum field theory features a set of
Dyson-Schwinger equations (DSEs), which constitute exact relations between \textit{all} n-point correlation functions of the theory, see
e.g.~\cite{Itzykson:1980rh,Nair:2005iw}. Another exact equation specifies the flow of the quantum field theory's effective action under repeated 
renormalisation group transformations, see~\cite{Wetterich:1992yh,Reuter:1993kw}. Such transformations correspond 
to coarse graining of a statistical system 
in the spirit of Wilson's renormalisation group, \cite{Wilson:1973jj}, and in its continuum treatment is 
called the functional renormalisation group (FRG). 
Unfortunately, neither of these exact systems of equations
can be solved exaclty, and truncations are necessary. Since the neglected classes of diagrams cannot be easily categorised in terms of 
a power counting of a variable control parameter, the systematics is more difficult to control than that of lattice simulations.
On the other hand, these methods apply directly to infinite volume, to the chiral limit and to real chemical potential. Hence they 
evade all fundamental difficulties of lattice simulations and provide a complementary approach to non-perturbatively deal with 
QCD directly.  A review of the applications to the QCD phase structure and the associated systematics can be found in~\cite{Fischer:2026uni}. 
\vskip0.1cm

\item \textbf{Low energy Landau-Ginzburg-Wilson effective theories}\\
This is a well-known and model independent approach going back to Landau.
The idea is to construct an effective field theory for the order parameter of a phase transition of interest, which is consistent with
all symmetries of the full theory, and whose couplings can, at least in principle, be matched by calculating some observables in 
both the full and effective theories. Alternatively, it can be interpreted as a coarse-grained free energy functional constructed from the 
microscopic Hamiltonian of interest, see~\cite{Goldenfeld:1992qy}, establishing a connection to the model of interest via the Wilsonian 
renormalisation group. 
This was historically the first approach applied to QCD phase transitions, before QCD became
tractable itself.
The phase structure of these effective models again requires preferably non-perturbative investigations, which might
however be technically easier than in QCD directly.

\end{itemize}

\section{The Columbia plot}

\begin{figure}[t]
\centering
\includegraphics[width=.4\textwidth]{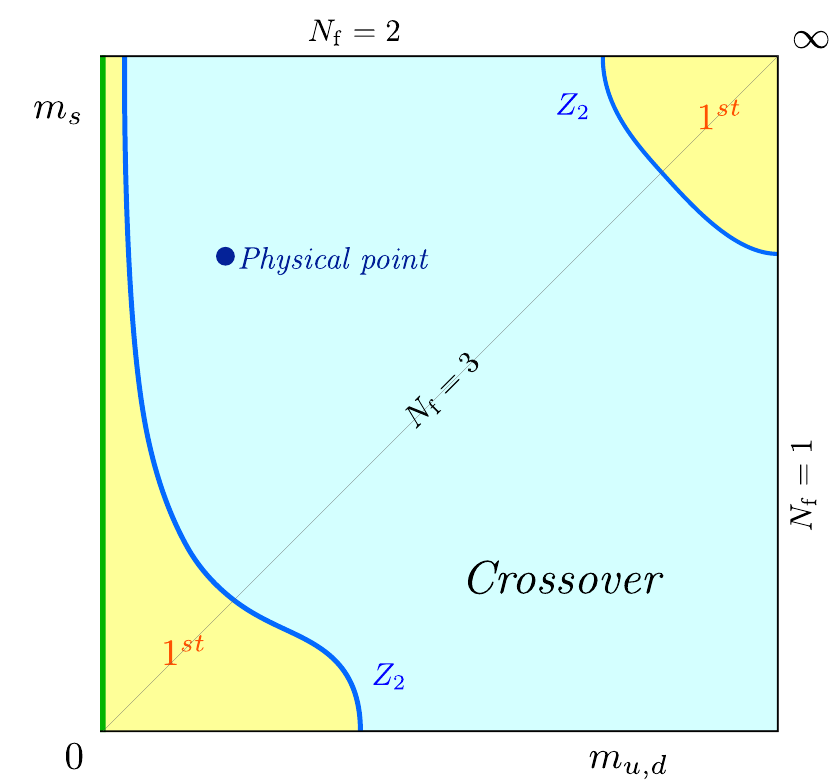} \hspace*{0.5cm}
\includegraphics[width=.4\textwidth]{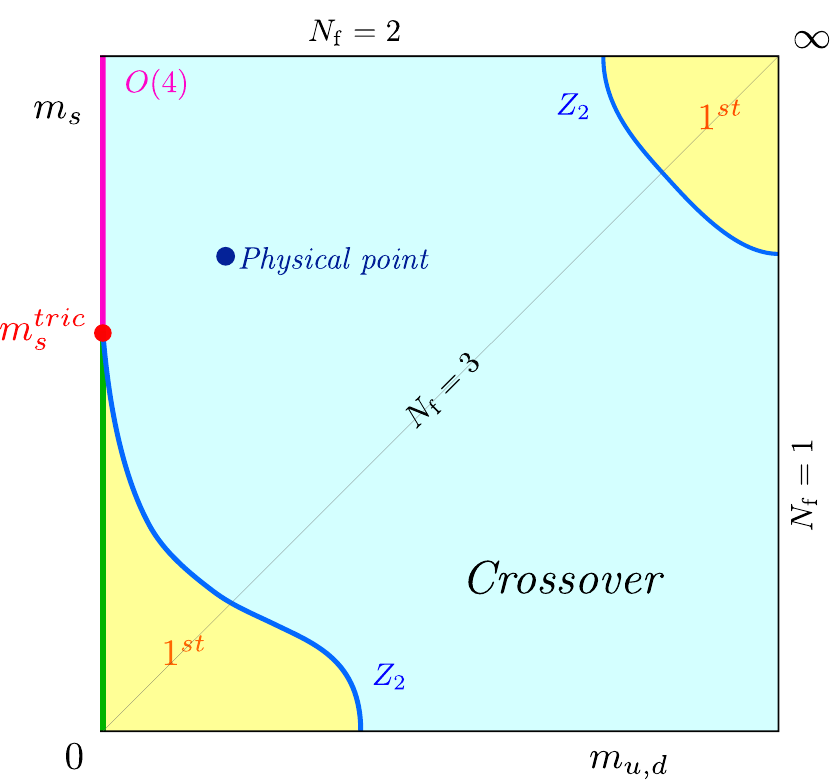}
\caption[]{
Scenarios predicted in \cite{Pisarski:1983ms} for the nature of the thermal QCD transition as a function of the quark masses, 
with a first-order (left) or a second-order (right) transition in the chiral limit of the light quarks. Every point 
of the plot represents a phase boundary, with~an implicitly
associated (pseudo-)critical temperature $T_c(m_{u,d},m_s)$. Here and in the following, 
 ``phase boundary'' refers to a (pseudo-)critical combination of parameters
irrespective of the nature of the transition, which can be first order, second order or crossover. From~\cite{Cuteri:2021ikv}.}
\label{fig:columbia}
\end{figure}
For the QCD thermal transition away from the physical point, it is customary to represent
the order of the
transition with $\nf=2+1$ quarks as a function of independently tuneable quark masses, $m_{u,d}$ and $m_s$, 
in terms of a so-called ``Columbia plot'', named after the institution of its first proponents in~\cite{Brown:1990ev}. Initially, this 
was motivated by the fact that lattice simulations could not yet be carried out for physical light quark mass values, as a means to 
locate simulation points relative to the static or chiral limits and the physical point. 
Two possible realisations, to~be discussed below, are shown in \fig\ref{fig:columbia}. It must be stressed that this is not an ordinary
plot of any function or data, but merely a schematic picture of the order of the thermal QCD transition as a function
of the quark masses, as they are independently varied between zero and infinity. This implies in particular that neither
axis is to scale. 
The Columbia plot should also not be confused with a phase diagram. Rather, every point 
in this plane has an associated (pseudo-)critical temperature $T_c(m_{u,d},m_s)$, and represents the 
boundary between the high- and low-temperature phases, which are distinguished by the behaviour of the
associated order parameter.
The colour scheme indicates the order of the 
corresponding transition. As discussed above, the physical point is in the crossover region.
When a quark mass is infinite, the corresponding flavour gets quenched and decouples 
from the dynamics, thus effectively reducing the number of dynamical flavours. Hence the upper
boundary ($m_s=\infty$) of the Columbia plot represents the $\nf=2$ theory, the right boundary ($m_{u,d}=\infty$) the $\nf=1$ theory,
and the diagonal $m_{u,d}=m_s$ the $\nf=3$ theory.

\subsection{The deconfinement phase transition \label{sec:heavy}} 

The limit $m_{u,d},m_s\rightarrow \infty$ is represented by
the upper right corner in \fig\ref{fig:columbia}, and corresponds to the fully quenched theory. This special case without 
dynamical fermions has been the first to be fully accessible by lattice Monte Carlo simulations.
It displays a first-order center-symmetry breaking phase 
transition in the continuum limit as shown in~\cite{Boyd:1996bx}, which can be interpreted as deconfinement of static quarks, cf.~\sect\ref{sec:center}.
A first-order transition proceeds by bubble nucleation, and the associated latent heat has recently also 
been computed in~\cite{Shirogane:2016zbf,Shirogane:2020muc} and \cite{Borsanyi:2022xml}.
The latest high-precision study, \cite{Borsanyi:2022xml},  quotes the critical temperature and the discontinuity in energy density as
\beq
T_cw_0=0.25384(32) \quad \Rightarrow \quad T_c\approx 285 \;\mathrm{MeV}, \qquad \frac{\Delta e}{T_c^4}=1.117(40).
\eeq 
Here we have used the value of the Wilson flow parameter $w_0$ at the physical point, c.f.~\cite{BMW:2012hcm}, 
in order to arrive at an energy scale for
the critical temperature.

In the presence of dynamical quarks with large but finite mass, the Polyakov loop represents the leading-order approximation to a quark
propagator, so it still makes sense to interpret the phase transition as a deconfinement transition. However,
the~center symmetry is now explicitly broken by $1/m_f$, and a heavy quark can always be removed from the system at  finite energy cost,
which is larger for $T<T_c$ and smaller for $T>T_c$. The first-order 
phase transition thus weakens with diminishing quark masses (i.e.~the discontinuity in the order parameter and the latent heat diminish), 
until it disappears along a second-order critical line.
Since there are no Goldstone bosons or other massless modes, one expects this line to belong to the 
3D $Z(2)$ or Ising universality class which is typical for liquid-gas-type endpoints, see e.g.~\cite{Goldenfeld:1992qy}. 
Contrary to the chiral limit, this entire region 
can be simulated directly and a complete non-perturbative understanding should be attainable in principle.
Of particular interest is the location of the critical line. 
Unfortunately, enormous spatial box sizes $aN_s$ in units of temperature, corresponding to lattice aspect ratios 
$N_s/N_\tau> 8$, are required before 
the dominating singular behaviour of the critical line can be isolated, see
~\cite{Cuteri:2020yke,Kiyohara:2021smr,Borsanyi:2021yoz,Kaiser:2022vjg}
Presumably, this is due to large non-singular
contributions in the heavy-mass region. 

This motivates simulations of partition functions with
truncated quark determinants expanded in the lattice hopping parameter, 
which is similar to an expansion in inverse quarks mass $\sim 1/m_f$.  These are 
numerically cheaper to evaluate and used in~\cite{Saito:2011fs,Ejiri:2019csa,Shirogane:2020muc,Kiyohara:2021smr,Ashikawa:2024njc,Kitazawa:2026vbv,Wada:2026tsk}.  
The endpoints observed in both, the full and hopping-expanded approaches, are consistent with the expected 3D Ising universality,
whose critical exponents are explicitly reproduced in~\cite{Kiyohara:2021smr}.
On the other hand, the critical bare quark mass values found in all those studies, and for all lattice spacings considered so far,
are $am_c>1$. The Compton wave length of such a heavy quark is smaller than a lattice spacing,
i.e.~the quarks cannot be resolved, leaving all results beset by large cutoff effects. 
Curing this problem requires significantly finer lattices, such that $am_c\ll 1$, which for a given critical temperature implies larger $N_\tau$.
Together with the spatial volume requirements mentioned above, this results in prohibitively large lattices, which cannot yet be
efficiently simulated.
For these reasons continuum extrapolations are not yet possible. 
\begin{figure}[t]
\vspace*{-1cm}
\centering
\includegraphics[width=.7\textwidth]{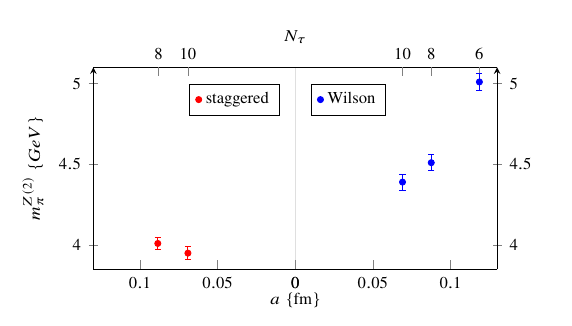}
\put(-260,110){\cite{Kaiser:2021rxe}}
\put(-260,100){\cite{Kaiser:2022vjg}}
\put(-150,110){\cite{Cuteri:2020yke}}
\caption[]{ 
Pion masses computed from the critical bare quark masses marking the $Z(2)$ endpoint of the $N_f=2$ deconfinement transition. 
The leading lattice correction governing a continuum extrapolation is $\sim a^2$ for
staggered and $\sim a$ for Wilson quarks. From~\cite{Kaiser:2022vjg}.}
\label{fig:mpi_heavy}
\end{figure}

A  comparison of the critical pion mass computed on the $N_f=2$
critical point using unimproved staggered
and Wilson
fermions is shown in \fig\ref{fig:mpi_heavy}, which gives an impression of the still sizeable cutoff effects.
The corresponding ratios of the critical pion mass over temperature can be compared across all approaches and actions, and are collected in 
Table \ref{tab:mcheavy}. For the coarser $N_\tau=6,8$ lattices, the hopping-expanded action is comparing well with the full Wilson simulations,
for larger $\nt$ one expects higher orders in the hopping expansion to be necessary. Qualitatively, the flavour dependence of both the 
full staggered simulations and the hopping-expanded results on $\nt=6$ in~\cite{Ashikawa:2024njc} show that  
\beq
am_c(\nf=1)\quad <\quad am_c(\nf=2)\quad <\quad am_c(\nf=3).
\eeq 
This is the expected qualitative behaviour of the critical line: a larger number of dynamical flavours need 
a smaller symmetry-breaking field $\sim m_f^{-1}$ each, for the same symmetry breaking effect. 
The vanishing of the first-order transition thus occurs for larger quark mass, the more degenerate flavours are present.

\begin{table}[b]
\begin{center}
\begin{tabular}{cccccc}
\toprule
\textbf{Action} & $\nf$ & \boldmath{$\nt$} & \boldmath{$m_{\pi}^c/T_c$} & \textbf{Ref.}  \\ 
\midrule
unimproved staggered &  2 & 8 & 14.3 & \cite{Kaiser:2021rxe} \\
unimproved staggered &  2 & 10 & 13.8 & \cite{Kaiser:2022vjg} \\ 
stout smeared staggered & 3 & 8  & 19.1 &  \cite{Borsanyi:2021yoz} \\ 
\midrule
unimproved Wilson & 2 & 6 & 18.1 & \cite{Cuteri:2020yke}  \\ 
unimproved Wilson & 2 & 8 & 16.0 & \cite{Cuteri:2020yke}  \\ 
unimproved Wilson & 2 & 10 & 15.3 & \cite{Cuteri:2020yke}  \\ 
unimpr. Wilson, hopping expanded & 2 & 6  & 18.1 & \cite{Kanaya:2024hgv}  \\ 
unimpr. Wilson, hopping expanded & 2 & 8 & 17.2 & \cite{Kanaya:2024hgv}  \\ 
\bottomrule
\end{tabular}
\end{center}
\caption[]{Pion masses calculated on the lattice for the critical quark mass values on the deconfinement critical line.
\label{tab:mcheavy} }
\end{table}

It is now interesting to compare with the functional Dyson-Schwinger study \cite{Fischer:2014vxa}, 
which operates directly in the continuum and in infinite volume. 
The results are qualitatively consistent in all respects with those from the lattice, but quantitatively there
are significant differences.
\cite{Fischer:2014vxa} quote the critical quark mass for the $N_f=2$ theory to be $\approx 460$ MeV or $m_c/T_c\approx 1.8$. 
In the heavy-quark region the bound states are non-relativistic and one would expect $m_\pi\approx 2m_q$,
so that the predicted first-order region comes out much larger than across all available lattice results. 
On the other hand, this functional work does not yet contain the most recent truncations of their systems of equations.
Thus, further work on 
cutoff and truncation effects is needed, before quantitatively reliable results are available for the location of the 
critical deconfinement line.
 
In summary, the center symmetry-breaking phase transition in the heavy-mass corner of the Columbia
plot is qualitatively understood. It is of first order and weakens to disappear at a critical line
of 3D $Z(2)$ universality. For the theory with $\nf=2$ heavy flavours, lattice investigations predict this boundary at about $m^c_\pi\sim 4$ GeV, with still
sizeable uncertainties $\sim 20\%$.  Once the values of the critical quark masses are finalised,
these results should permit
a detailed understanding of the deconfinement transition and screening effects of non-relativistic quarks. This can then 
be compared and contrasted with the relativistic mass configuration of QCD at the physical point, and should help
with the physical interpretation of the dynamical changes observed in the physical crossover region.

\subsection{The chiral phase transition: historical perspective \label{sec:hist}}

The situation is far more difficult in the opposite limit of massless quarks, because lattice QCD in this 
limit cannot be simulated directly. 
For several decades expectations have been shaped by the seminal analysis of \cite{Pisarski:1983ms}. 
Since QCD was not tractable at the time, they analysed an
effective Landau-Ginzburg model for the order parameter, representing the low energy sector of QCD. 
An obvious candidate is the linear sigma model describing
the spontaneous symmetry breaking in the system of pions and sigma mesons, 
augmented by a 't Hooft determinant, c.f.~\cite{tHooft:1976rip}, in order to account for the anomalous $U(1)_A$ symmetry.
Since finite temperature shortens the euclidean time direction, which then cannot accommodate an infinite correlation length at a second-order 
transition, three-dimensional models are appropriate
at finite temperature. \cite{Pisarski:1983ms} investigated the~renormalisation group flow of the couplings based on
the perturbative epsilon expansion, and analysed for which configurations there are infrared-stable fixed points signalling 
second-order phase transitions. Their results predict the chiral phase
transition to be of first order for all $\nf\geq 3$, whereas the case of $\nf=2$ is found to crucially depend
on the fate of the anomalous $U(1)_A$ symmetry. If the latter remains broken at $T_c$, 
the chiral transition was concluded to be second
order with $O(4)$ universality, whereas its effective restoration would enlarge the chiral symmetry and 
lead to a first-order transition. 
For non-zero quark masses, chiral symmetry is explicitly broken.
A first-order chiral phase transition then weakens to disappear
at a $Z(2)$ second-order critical boundary, just like the deconfinement transition in the heavy mass regime.
On the other hand, a second-order transition tuns to an analytic crossover immediately with infinitesimal quark masses. 
This leaves the two scenarios for the Columbia plot depicted
in \fig\ref{fig:columbia}.

These results were qualitatively confirmed by numerical simulations of three-dimensional sigma 
models in \cite{Gausterer:1988fv} and by a high-order perturbative expansion in fixed dimensions in \cite{Butti:2003nu}.
Later studies applying FRG methods  to analyse Landau-Ginzburg models came to the same 
conclusions, see \cite{Fukushima:2010ji,Grahl:2013pba,Resch:2017vjs}, 
with the exception of a second-order transition seen for $N_f=3$ on mean field level
in a quark meson model~\cite{Resch:2017vjs}.
A slight modification of these scenarios was obtained for the case where the anomalous $U(1)_A$ is effectively restored
at the transition temperature. 
A high-order perturbative analysis by \cite{Pelissetto:2013hqa} and an FRG study in \cite{Grahl:2014fna}
find a possibility for a second-order chiral transition also in this case, but~with a symmetry breaking pattern
resulting in a different universality class, $U(2)_V\times U(2)_A/U(1)_V$.  
\begin{figure}[t]
\begin{minipage}{0.35\textwidth}
\includegraphics[height=7.5cm]{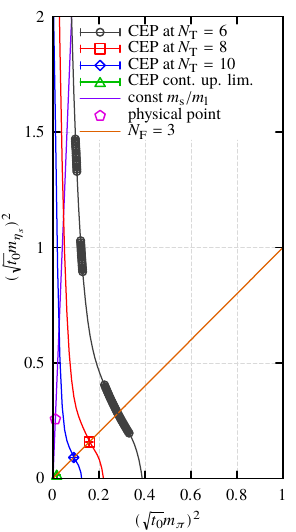}
\end{minipage}
\begin{minipage}{0.5\textwidth}
\begin{center}
\textbf{Critical pion mass for $\boldmath{\nf=3}$ lattice QCD}
\end{center}
\begin{tabular}{cccc}
\toprule
\textbf{Action} & \boldmath{$\nt$} & \boldmath{$m_{\pi}^c$} & \textbf{Ref.}  \\ 
\midrule
unimproved staggered & 4 & $\sim 290$ MeV & \cite{Karsch:2001nf}  \\ 
unimproved staggered & 6 & $\sim 150$ MeV & \cite{deForcrand:2007rq} \\ 
p4-improved~staggered & 4 & $\sim  67$ MeV & \cite{Karsch:2003va} \\ 
HISQ staggered & 6 & $\lesssim 45$ MeV & \cite{Bazavov:2017xul}  \\ 
stout smeared staggered & 4-6 & $\sim 0$? & \cite{Varnhorst:2015lea} \\ 
\midrule
Wilson-$O(a)$-impr. & 6-8 & $\sim 300$ MeV & \cite{Jin:2014hea}  \\ 
Wilson-$O(a)$-impr. & 4-10 & $\lesssim 170$ MeV & \cite{Jin:2017jjp}  \\
Wilson-$O(a)$-impr. & 4-12 & $\lesssim 110$ MeV & \cite{Kuramashi:2020meg}  \\
\bottomrule
\end{tabular}
\end{minipage}
\caption[]{\textbf{Left}:  Columbia plot expressed in $\eta,\pi$-masses in 
units of the Wilson flow parameter $t_0$, based on simulations with the $O(a)$-improved Wilson action.
The first-order region includes even the physical point on coarse lattices, but~shrinks drastically as $\nt$ is increased, i.e.~the lattice
spacing is decreased. From~\cite{Nakamura:2019gyy}. {\textbf{Right}}: Results from different lattice discretisations for the 
pion mass calculated on the $Z(2)$-boundary of the $\nf=3$ theory, i.e.~on the diagonal in the figure. From~\cite{Philipsen:2021qji}.
\label{fig:nf21} }
\end{figure}

Early lattice QCD simulations (without sophisticated finite size scaling analyses) on coarse $N_\tau=4$ lattices were 
consistent with the expected scenarios shown in 
\fig\ref{fig:columbia}: A first-order region could be clearly seen for $\nf=3$, whereas the smallest 
available masses were consistent with a continuous transition or crossover for $\nf=2$, both for unimproved
staggered fermions in \cite{Brown:1990ev} and unimproved Wilson fermions in \cite{Iwasaki:1996zt}.
More recently, and using finite size scaling of cumulants of the order parameter, 
a narrow first-order region was also identified for $\nf=2$ on coarse $N_\tau=4$ latticies using unimproved 
staggered fermions, see~\cite{Bonati:2014kpa,Cuteri:2017gci}, as well as
unimproved Wilson fermions, see \cite{Philipsen:2016hkv}. 
Since then a large number of lattice QCD simulations has been devoted to disentangle which situation is realised in the continuum.
However, the location of the $Z(2)$ boundary
is found to vary widely between different discretisations or lattice spacings,
as shown by the examples compiled in \fig\ref{fig:nf21}. Unless one or the other discretisation is fundamentally flawed, all results must
converge to the same continuum limit, so the observed scatter in the location of the $Z(2)$-boundary indicates large cutoff effects.
\fig\ref{fig:nf21} (left) shows an investigation of the chiral critical line using $O(a)$-improved 
Wilson fermions from \cite{Nakamura:2019gyy}. 
Note that this discretisation features a wide first-order region, which even contains the physical point 
on the coarser lattices. This must be a lattice artefact, and indeed the first-order region rapidly
shrinks as $\nt$ is~increased (the lattice gets finer). 
The general observation is that the first-order region of the chiral phase transition shrinks drastically as either
the lattice is made finer, or improved staggered lattice actions are used. 
It is only in recent years that a coherent picture compatible with all these different results has emerged.

\subsection{The chiral phase transition: state of the art}

\subsubsection{$\mathbf{\nf=2+1}$ QCD with physical strange quark mass  \label{sec:scale}}

Of particular interest in the Columbia plot is the region around the physical point.
While the transition there is known to be an analytic crossover in the continuum, cf.~\cite{Aoki:2006we}, 
the physical light quark masses may be viewed as a
small symmetry breaking field distorting the theory with two massless quarks. The question then arises whether the physical point is in the scaling region
of the critical line to the left of it, such that its thermal transition bears an imprint of critical scaling of one or the other kind, cf.~\fig\ref{fig:columbia}. 
If this were to be the case, it might have experimental consequences.
Conversely,
in theoretical calculations with tuneable quark masses  the associated scaling behaviour can be used to draw conclusions about the chiral limit of QCD.

Lattice investigations using the Highly Improved Staggered Quark (HISQ) action
thus start at the physical point, and then gradually reduce the light quark mass value, until~they correspond 
to $m_\pi \approx 45$ MeV, on~lattices $N_\tau=6,8,10$, see \cite{Ding:2019prx,Kaczmarek:2020err}. 
No sign of a first-order transition is detected.
The analysis employs a renormalisation group invariant combination of chiral condensates as order parameter, 
representing the magnetisation-like variable $M$,
and the light quark masses $m_l=m_{u,d}$ in units of the strange quark mass as symmetry breaking field $H$,
\beq
M=\Delta_{ls}=2(m_s\langle\bar{\psi}\psi\rangle_l-m_l\langle \bar{\psi}\psi\rangle_s)/f_K^4,\quad H=m_{l}/m_s\;.
\label{eq:delta_ls}
\eeq 
In the vicinity of a critical point the order parameter and its susceptibility are dominated by universal scaling functions 
\beq
M(t,h)=h^{1/\delta}f_G(z)+\ldots\;, \quad \chi_M(t,h)=\frac{\partial M}{\partial H}=h_0^{-1}h^{1/\delta-1}f_\chi(z)+\ldots\;,
\eeq
with a scaling variable $z=t/h^{1/\beta\delta}$ expressed in terms of the reduced temperature and external field, 
$t=t_0(T-T^0_c)/T^0_c, h=H/h_0$, respectively. These contain the unknown critical temperature in the chiral limit, $T_c^0$, and~
two non-universal parameters $t_0,h_0$. Approaching the chiral limit by a sequence of simulations, one can test the data for scaling behaviour.
\begin{figure}[t]
\centering
\includegraphics[width=0.42\textwidth]{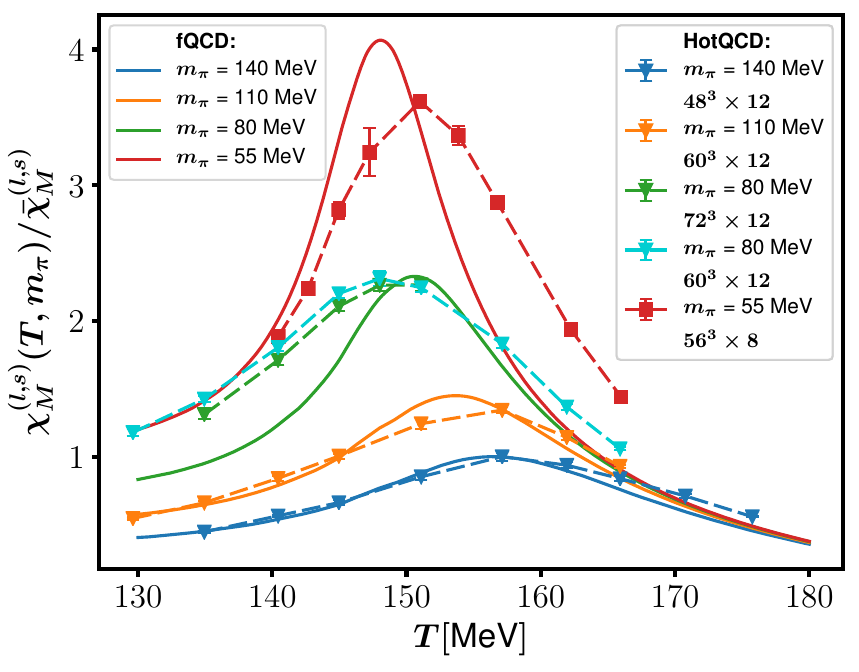}\hspace*{1.0cm}
\includegraphics[width=0.49\textwidth]{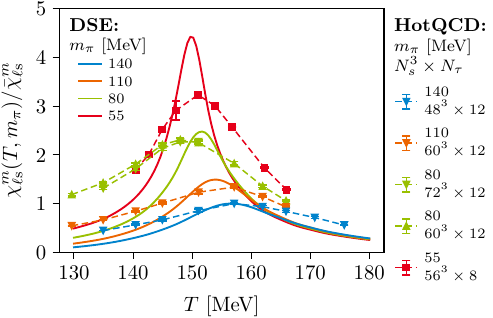}
\caption[]{Chiral susceptibility at the physical strange quark mass for a range of decreasing light quark masses on
$\nt=8$ lattices with HISQ action from \cite{Ding:2019prx}, compared to FRG predictions (left,figure from~\cite{Braun:2020ada}),
and DSE predictions (right, figure from  ~\cite{Bernhardt:2023hpr}).
}
\label{fig:2+1_scaling}
\end{figure}
\fig\ref{fig:2+1_scaling} (left) shows the chiral susceptibility as a function of temperature, normalised to the peak
value at the physical pion mass, $\bar{\chi}_M=\mathrm{max} \Big(\chi_M(m_\pi=140 \mathrm{MeV})\Big)$. 
A considerable reduction of the pseudo-critical temperature, defined by the peak position of the susceptibility, is apparent as
the light quark mass is reduced. Moreover, the~peak height is growing towards the chiral limit, as expected when approaching a true phase 
transition, where it has to diverge in infinite volume. 
From the susceptibility follows a similar scaling expression for the pseudo-critical crossover temperature, which can be fitted to the data 
assuming known values for the critical exponents, in order to determine the critical
temperature in the chiral limit, 
\beq
T_{pc}(H)=T_c(m_l=0)\Big(1+\frac{z_X}{z_0}H^{1/\beta\delta}\Big) + \mbox{sub-leading}\;. 
\label{eq:tc}
\eeq
In~\cite{Ding:2019prx} the variation between the possible sets of critical exponents, belonging to one of $O(4), O(2), Z(2)$, 
is observed to be very small, so that an
extrapolation makes sense even without knowledge of the true universality class.
While it thus is difficult to distinguish between $O(4)$ and $Z(2)$ critical behaviour, it is apparent that any finite critical pion mass bounding
a first-order region has to be excessively small to be consistent with the data.
Furthermore, the~extrapolations were checked to be
stable under an exchange of the order of the continuum and chiral extrapolations, which thus appear to be robust. This leads to the critical temperature 
$T_c(m_l=0)=132^{+3}_{-6}$ MeV as a first important result characterising the chiral phase transition in the massless~limit.

Also shown in \fig\ref{fig:2+1_scaling} is the comparison with two completely different calculations using FRG methods (left) and
DSE methods (right), each
displayed by the solid lines and compared to the same lattice data. 
One observes an emerging tension with the lattice data in both functional approaches as the quark masses approach the chiral limit, leading 
to a slightly larger critical temperature $T_c\approx 142 \;\mathrm{MeV}$ in the FRG case, see \cite{Braun:2020ada,Braun:2023qak},
and $T_c\approx 147 \;\mathrm{MeV}$ in the DSE case, see \cite{Bernhardt:2023hpr}.

\begin{figure}[t]
\centering
 \hspace*{0.5cm}
 \includegraphics[width=0.48\textwidth]{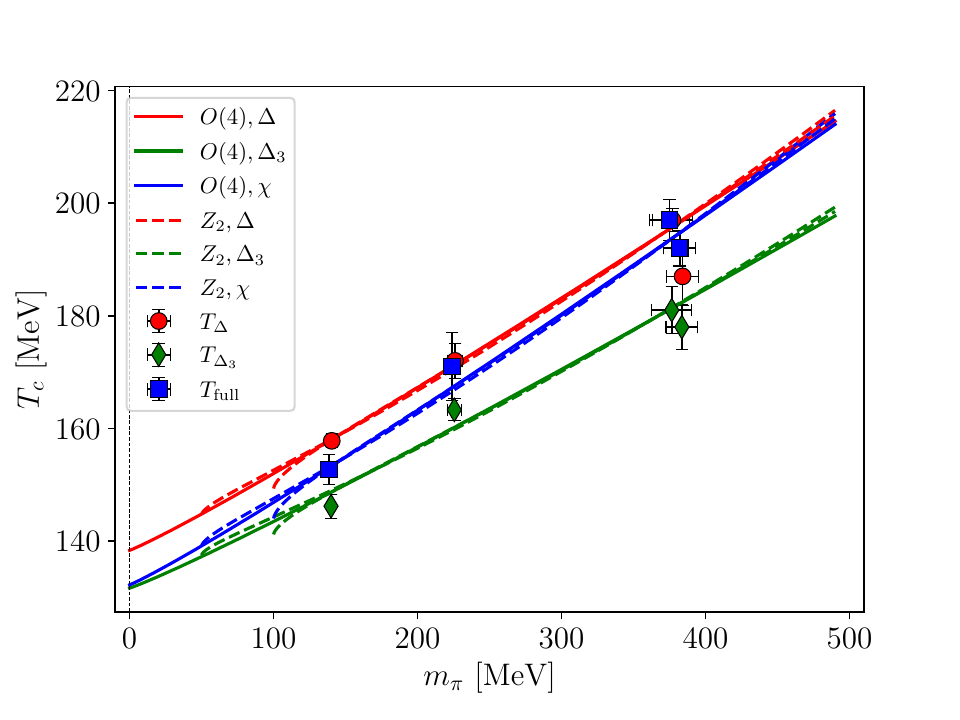}
\includegraphics[width=.46\textwidth]{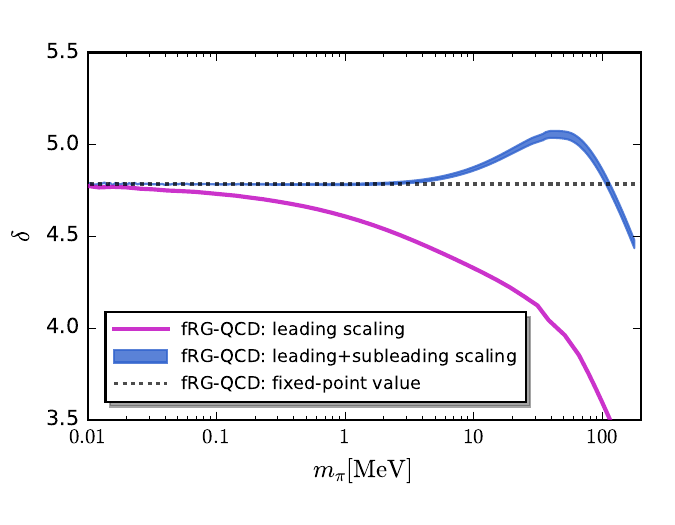}
\caption[]{\textbf{Left}:  Crossover temperature defined by the chiral susceptibility $\chi$, the~inflection
point of the chiral condensate $\Delta$ or an additively renormalised chiral condensate $\Delta_3$, for~$\nf=2+1+1$ 
twisted mass Wilson fermions close to the continuum. Lines represent chiral extrapolations according to the $O(4)$ second-order
or finite $Z(2)$-critical mass scenario. From~\cite{Kotov:2021rah}. 
\textbf{Right}: 
FRG study of the pion mass range over which the critical exponent $\delta$ assumes its $O(4)$ value following the scaling law~(\ref{eq:chiscale}).  
From \cite{Braun:2023qak}.}
\label{fig:scaling}
\end{figure}

Simulations with Wilson fermions do not yet reach such small quark masses, but~are fully consistent
with this picture down to the physical pion mass. 
In particular, extrapolations of the pseudo-critical temperature to the chiral limit have also been
attempted by an investigation using  $\nf=2+1+1$ $O(a)$-improved twisted mass Wilson fermions in \cite{Kotov:2021rah},
with strange and charm quark masses close to their physical values. 
In these simulations lattice spacings are held fixed 
in a range $a/\mathrm{fm}\in[0.062,0.082]$, and~temperature is varied by $\nt\in[12,20]$.
Pseudo-critical temperatures defined in three different ways are shown as a function of pseudo-scalar (pion) mass
in \fig\ref{fig:scaling} (left), together with extrapolations to the chiral limit. These employ again either 
$O(4)$ exponents or $Z(2)$ exponents and a critical pseudo-scalar mass up to $m^c_\pi\sim 100$ MeV. Within the given accuracy it is not
possible to distinguish between these two scenarios, which is not surprising given one is further away from the chiral limit than in 
the case of the staggered data discussed above.
The resulting critical temperature 
in the chiral limit, $T_c ^0=134^{+6}_{-4}$ MeV,  is therefore also robust under changes of the critical exponents, and in remarkable quantitative
agreement with the staggered result.

A compilation of critical temperature values under variations of the light quark masses, lattice spacings and calculational method
is displayed in Table \ref{tab:tc}. 
Note that the two different functional results for the critical temperature are close to each other, as are the two continuum extrapolated lattice
results from different discretisations. It will be interesting to see how the discrepancy evolves once further refinements
are available for all approaches. While we have not yet reached an era of high precision results,
the quantitative agreement between functional and lattice results to better than 12\% in the critical temperature is certainly quite remarkable, 
given the completely different systematics of the approaches. We may conclude that the value of $T_c(m_{u,d}=0)$ is significantly lower than the pseudo-critical temperature at the physical point.
\begin{table}[b]
	\centering
	\def\arraystretch{1.5}
	\begin{tabular}{c|c|ccccc}
		\hline
		\boldmath{$m_\pi$ [MeV] }        &                      & \boldmath{$0$}   &
		\boldmath{$55$}                  & \boldmath{$80$}                  & \boldmath{$110$}
		&
		\boldmath{$140$}\\
		\hline
		\multirow{6}{*}{\boldmath{$\Tc \ [\mathrm{MeV}]$} }
		& HISQ, cont.+chiral extrap.~\cite{Ding:2019prx}&  $132^{+3}_{-6}$   &
		-                    & - &  - & -  \\
		\cline{2-7}
		& tm Wilson, cont.+chiral extrap.~\cite{Kotov:2021rah}&  $134^{+6}_{-4}$   &
		-                    & - &  - & -  \\
				\cline{2-7}
		& HISQ ($N_\tau = 12$)~\cite{Ding:2019prx}& -     &
		-                    & $149.7^{+0.3}_{-0.3}$ & $155.6^{+0.6}_{-0.6}$ &
		$158.2^{+0.5}_{-0.5}$  \\
		\cline{2-7}
		& HISQ ($N_\tau = 8$)~\cite{Ding:2019prx} & -     &
		$150.9^{+0.4}_{-0.4}$ & $153.9^{+0.3}_{-0.3}$ & $157.9^{+0.3}_{-0.3}$ &
		$161.0^{+0.1}_{-0.1}$  \\
		\cline{2-7}
		& DSE~\cite{Bernhardt:2023hpr} &&
		$145.7$               & $147.5$               & $150.2$               &
		$153.3$ \\
		\cline{2-7}
		& DSE~\cite{Bernhardt:2023hpr}  &$146.7$&
		$149.9$               & $151.6$               & $154.0$               &
		$156.7$ \\
		\cline{2-7}
		& FRG~\cite{Braun:2020ada}                & $142$ &
		$148.0$               & $150.5$               & $153.6$               &
		$156.3$                \\
		\cline{2-7}
		& FRG--DSE~\cite{Gao:2021vsf}                & $141.3$ &
		$146.5$               & $149.1$               & $152.1$               &
		$155.4$                \\
		\hline
	\end{tabular}
	\caption{\label{tab:tc}%
		Compilation of (pseudo-)critical temperatures for different up/down-quark masses
		corresponding to different pion masses at fixed physical strange-quark
		masses. Modified from~\cite{Bernhardt:2023hpr}.
	}
\end{table}

What can be said about the nature of the chiral phase transition with physical strange quark mass?
The lattice bounds the width of a potential first-order region  
to a small fraction of the physical pion mass.
As we have seen, the numerical proximity of the critical exponent combinations $1/(\beta\delta)$  
for the 3D $O(2),O(4)$ and $Z(2)$ universality classes allows for a robust extrapolation of the chiral
transition temperature to the massless limit with remarkably small uncertainties. Conversely this statement
implies, however, that with the present accuracy it is impossible to unambiguously identify the universality class in this way. This would require
an exponential increase in statistics, or another observable more sensitive to the details of the scaling behaviour. 
On the other hand,  FRG analyses can tackle this question directly, as they operate in infinite volume 
and can put the quark mass explicitly to zero. In ref.~\cite{Braun:2023qak} the authors
observe their particular truncation of flow equations to reduce to those of a 3D $O(4)$ model in the scaling region, which 
thus fixes the universality class. Further, they define the scaling region of the $O(4)$-chiral limit as that range of pion masses,
for which the light quark chiral condensate obeys the scaling relation
\beq
\Delta_l(m_l\big) = m_l \frac{T}{V}\int_0^{1/T}d\tau \int d^3x\; \;\!\big\langle \bar q(x)\,q(x) \big\rangle,\quad
\bar\Delta_{l}^{\rm (crit)}(m_\pi)= B_c\, m_\pi^{2/\delta}\big( 1+ a_m m_\pi^{2 \theta_H}),
\label{eq:chiscale}
\eeq
with a critical exponent $\theta_H$ characterising the first subleading correction, see \cite{Zinn-Justin:2002ecy}. 
The value of the critical exponent $\delta$ obtained from 
fitting this scaling form to results from the flow equations is shown in \fig\ref{fig:scaling} (right). Taking the leading correction to scaling into account,
the scaling law (\ref{eq:chiscale}) starts to break down once pion masses exceed $\sim 5$ MeV. This predicts the scaling window
of the chiral phase transition around the massless light quark limit to be excessively small. 
With such a small scaling window
the physical point is too far away in quark mass to 
be sensitive to the universality class in the chiral limit. It will be interesting to see how future lattice results with improved accuracy 
will compare with this prediction from functional methods.

\subsubsection{The lattice chiral phase transition as a function of $\nf$  \label{sec:tric}}

While the agreement between the HISQ lattice and functional results for $\nf=2+1$ QCD is encouraging, the 
discrepancies between different discretisations, and in particular the fate of the $\nf=3$ transition on the lattice, need to be 
understood before conclusions can be drawn. After all, \textit{every} reasonable lattice action must eventually lead to the same critical line 
in the continuum limit.  
\begin{figure}[t]
\includegraphics[width=0.31\textwidth]{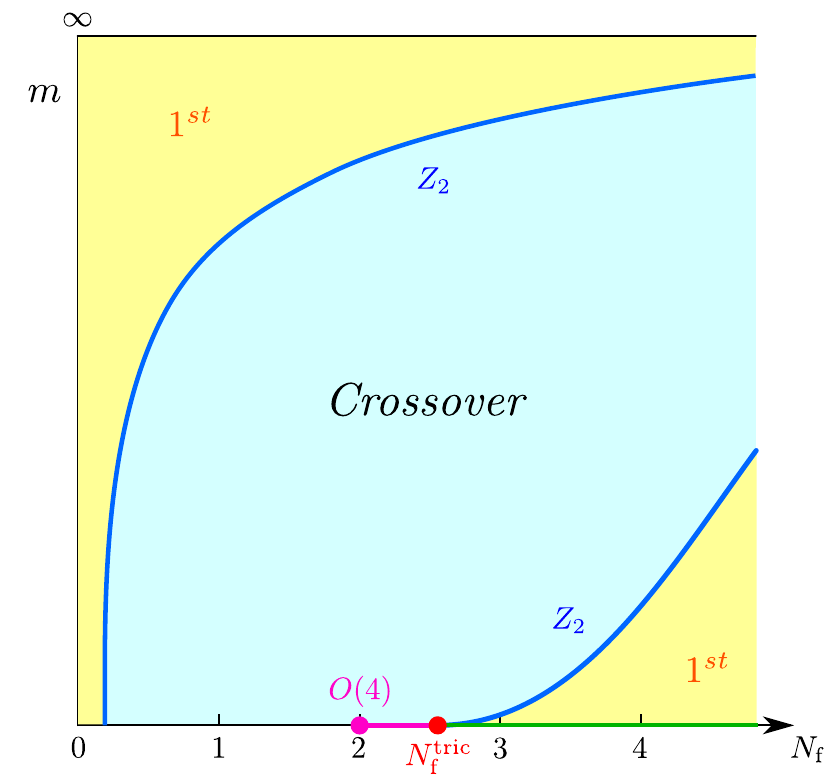}
\includegraphics[width=0.35\textwidth]{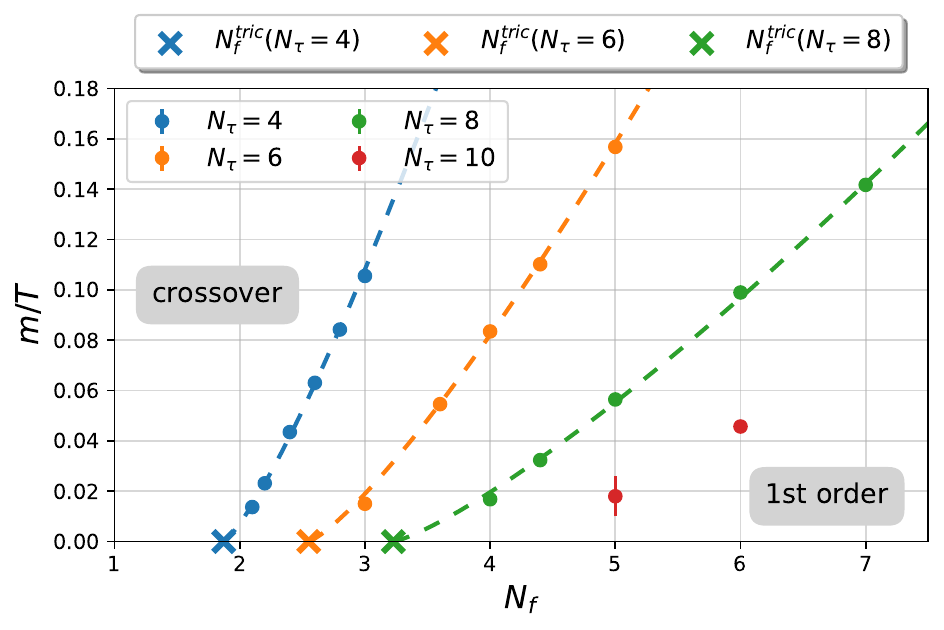}
\includegraphics[width=0.35\textwidth]{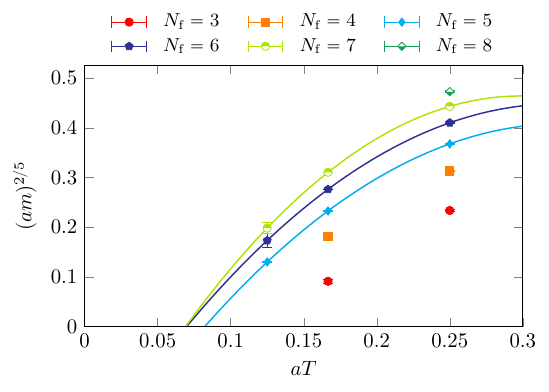}
\put(-120,80){\small crossover}
\put(-50,30){\small 1st order}
\caption[]{
\textbf{Leftt}: Columbia plot for mass-degenerate quarks, equivalent to the version in \fig\ref{fig:columbia} (right). From~\cite{Cuteri:2021ikv}.
\textbf{Middle}: 
The chiral critical line separating crossover from first-order transitions for unimproved staggered fermions on $\nt=4-10$ lattices~\cite{Cuteri:2021ikv,Klinger:2025xxb}. Updated from~\cite{Klinger:2025xxb}. 
\textbf{Right}: The same chiral critical lines shown in the
 $(am,aT)$-plane. From~\cite{Cuteri:2021ikv}. }
\label{fig:nf_columbia}
\end{figure}

To achieve
a consistent picture covering all available lattice results, it is necessary to understand the interplay between
cutoff effects and the other parameters of the theory. For this purpose, it is helpful to consider a slightly 
modified parameter space with degenerate quarks only.
Interpolation between the $\nf=3$ and $\nf=2$ theories by varying the strange quark mass $0\leq m_s \leq \infty$ 
is then replaced by a continuous variation of $\nf\in[2,3]$, see \cite{Cuteri:2017gci}.
Starting with integer $\nf$, after~Grassmann integration over quark fields
the QCD partition function reads   
\beq
Z(\nf,g,m)=\int {\cal D}A_\mu \; (\det M[A_\mu,m])^{\nf}\; e^{-S_g[A_\mu]}\;.
\eeq
This can formally be viewed as a statistical system of gauge field variables depending on a continuous parameter $\nf$.
In the lattice formulation with rooted staggered fermions, whose determinant
is raised to the power $\nf/4$ in order to describe $\nf$ mass-degenerate quarks, this is  already 
employed for integer $\nf$-values and trivial to generalise. The
Columbia plot from \fig\ref{fig:columbia} (right) then translates to the version shown in \fig\ref{fig:nf_columbia} (left),
with the tricritical strange quark mass replaced by a tricritical
number of flavours, $2<\nf^\mathrm{tric}<3$, which again separates a triple line of first-order phase transitions from a line of second-order
phase transitions in the chiral limit. 
Because there is no chiral transition for the $\nf=1$ theory, a~tricritical point at some $\nf^\mathrm{tric}>1$
is guaranteed to exist if there is a first-order region for any $\nf>1$. 
For the lattice theory, this version of the Columbia plot gets extended in an additional direction parametrised
by the lattice spacing.
The $Z(2)$-critical boundary then traces out a chiral critical surface, which terminates in a tricritical line in the 
chiral limit $am=0$ of the lattice theory at finite lattice spacing. 
In this way the influence of $\nf$  as well as cutoff effects on the chiral transition can be studied systematically for every
given discretisation.

Numerical results obtained in \cite{Cuteri:2017gci,Cuteri:2021ikv,Klinger:2025xxb} using unimproved staggered fermions for a wide range of flavours are
shown in \fig\ref{fig:nf_columbia} (middle), with the lines representing the $Z(2)$ boundary for decreasing lattice spacing, 
parametrised by $\nt=4,6,8, 10$, respectively.
One observes a region of first-order transitions, which is growing both
with $\nf$ and with increasing lattice spacing. The cutoff
effects are enormous, 
and no convergence to a continuum critical mass $m_c/T=\nt\, am_c$ is discernible for any $\nf$. 
The same is true for the intercepts of the critical lines
at $am=0$, which trace out a  tricritical line $\nf^\mathrm{tric}(\nt)=\nf^\mathrm{tric}(aT)$. The $Z(2)$ boundary lines approach their associated 
tricritical point by the leading-order scaling 
relation with known exponents, see \cite{Cuteri:2017gci} for more detailed explanations,
\begin{align}\label{eq:mscale}
  am_c\big(\nf(\nt),\nt\big)
    &= D(\nt)\Big( \nf-\nf^\mathrm{tric}(\nt)\Big)^{5/2}+\ldots \;.
\end{align}
 As $\nt$ increases (the lattice gets finer), the intercept shifts to the right, i.e.~the larger the tricritical value
 of $\nf$: 
 On an $\nt=4$ lattice, 
 the $\nf=2,3$ massless theories both show a first-order transition, and the Columbia plot looks as in \fig\ref{fig:columbia} (left).
 By contrast, on $\nt=6$ the theory with $\nf=2$ is in the second-order region while the theory with $\nf=3$ is in the first-order region,
 representing the scenario \fig\ref{fig:columbia} (right). 
 But on $\nt=8,10$ the critical line keeps moving right, so what is the continuum limit of the tricritical point, $\nf^\mathrm{tric}(\nt\rightarrow \infty)$? 
  
The picture gets sharpened when viewed in a different variable pairing in \fig\ref{fig:nf_columbia} (right), where the same
critical lines are plotted, with masses rescaled by the tricritical exponent, as a function of $aT=\nt^{-1}$ for fixed $\nf$-values. 
In this case the appropriate tricritical scaling relation is
\begin{equation}\label{eq:T_m}
         \atc(am,\nf) = 
         \attric(\nf) + E_1(\nf) (am)^{2/5} + E_2(\nf)(am)^{4/5} 
         + \order{(am)^{6/5}}\;.
\end{equation}
Only a slight curvature is exhibited by those $\nf$-lines with three data points, which thus are compatible
with next-to-leading order scaling and a tricritical point at some finite $\nt^\mathrm{tric}(\nf)$. These tricritical points represent
the inversion of the tricritical line $\nf^\mathrm{tric}(\nt)\rightarrow \nt^\mathrm{tric}(\nf)$.  

The existence of a finite $\nt^\mathrm{tric}(\nf)$ in the lattice phase structure has far-reaching
consequences for the continuum limit.
The latter is represented by $(am,\nt^{-1})=(0,0)$, which can be approached along different lines
of constant physics, representing theories with different values for, e.g.,~the vacuum pion mass. For~any $\nf$ with 
a finite $\nt^\mathrm{tric}(\nf)$, the~parameter region of first-order transitions is \textit{not} continuously connected to
the continuum limit, and~thus represents a cutoff effect without physical meaning. 
In other words, for~all $\nt>\nt^\mathrm{tric}$, simulations will only show crossover behaviour for 
\textit{any} vacuum pion mass, such that the phase transition in the continuum chiral limit is approached from
the crossover, and~corresponds to an isolated second-order point. 
As in the other variable pairing, a continuum limit for the tricritical point is not discernible and thus has to satisfy $\nf^\mathrm{tric}>7$.
In fact, preliminary results for $\nf=8$ from \cite{Klinger:2026pbe} suggest that such a continuum limit does not exist, with the line of tricritical points terminating
in  an unphysical bulk transition, which is equally disconnected from the continuum limit.
The conclusion suggested by studies with unimproved 
staggered fermions then is that all theories with $\nf=2-7$ feature second-order chiral phase transitions in the limit of massless
quarks, unless additional first-order transitions appear on finer lattices not yet simulated.

\begin{figure}[t]
\centering
\includegraphics[width=0.42\textwidth]{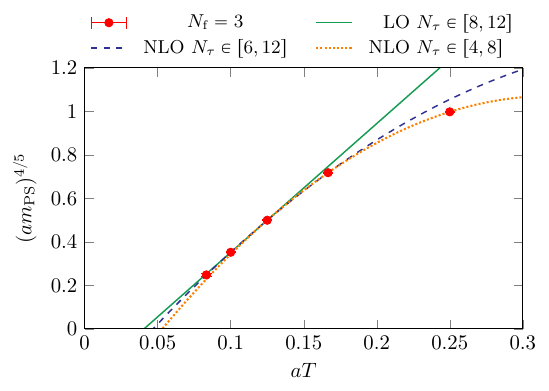}
\put(-140,80){\small crossover}
\put(-60,50){\small 1st order}
\hspace*{1cm}
\includegraphics[width=0.42\textwidth]{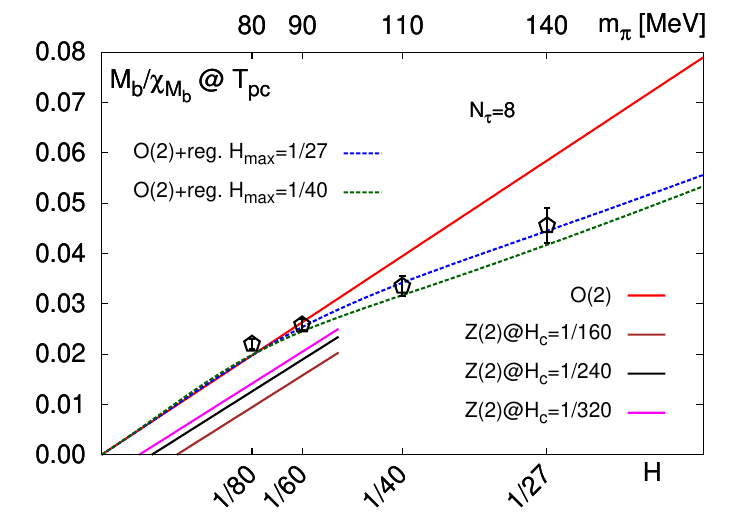}
\caption[]{\textbf{Left}: The chiral critical line separating first-order transitions (below) from crossover (above) for $\nf=3$ $O(a)$-improved Wilson fermions. Data from \cite{Kuramashi:2020meg}, figure from~\cite{Cuteri:2021ikv}.  
\textbf{Right}: The ratio of chiral condensate and chiral susceptibility versus the quark mass ratio
H compared to scaling predictions from the O(2) and Z(2)
universality classes. From~\cite{Dini:2021hug}.
}
\label{fig:m_nt}
\end{figure}

This finding contradicts the previous understanding  of the scenarios discussed in \sect\ref{sec:hist}.
It is therefore important to verify it with other discretisations. Returning to the $\nf=3$ critical pion masses
computed with an O(a)-improved Wilson fermion action from \fig\ref{fig:nf21},
the same $\nf=3$ data are plotted in  \fig\ref{fig:m_nt} (left), with~the vertical axis rescaled so that, using $m_\pi^2\sim m_{u,d}$, it is proportional
to the appropriate power of the quark mass as a tricritical scaling field. Perfect tricritical scaling is observed, with
extrapolations that are robust under variation between leading and next-to-leading order fits, as well as when using only 
the coarsest lattices \mbox{$\nt=4,6,8$}. Hence, also for O(a)-improved Wilson fermions
the first-order transitions observed on coarse lattices are not analytically connected to the continuum limit, which then
must represent a second-order transition. Note that the tricritical value $\nt^\mathrm{tric}$ is significantly larger than in the staggered case.
This is consistent with the fact that Wilson fermions break the chiral symmetry completely, while staggered fermions retain
a subgroup of the global symmetry. Finer lattices are therefore required in the former case, before the symmetry 
of the continuum theory is sufficiently reproduced. 
These observed lattice phase structures are thus a prime example illustrating the necessity of approaching the continuum
and chiral limits in \textit{this} order, if unphysical cutoff effects are to be avoided. 
\unskip

A third discretisation producing results consistent with these findings is the HISQ action, now employed to
study the $\nf=3$ degenerate quark situation in \cite{Dini:2021hug}. As already mentioned in the table of \fig\ref{fig:nf21}, no first-order transition is
encountered for the available masses. The strategy then is the same as described in \sect\ref{sec:scale}, namely to decrease
the quark mass gradually and test for distinguishable scaling behaviour for the chiral condensate and its susceptilbility, as shown
in \fig\ref{fig:m_nt} (right) for $\nt=8$ data. Here one exploits that staggered fermions at any finite lattice spacing have a
reduced $O(2)$ symmetry in the chiral limit, which is to be compared with $Z(2)$ scaling associated with the boundary of 
a first-order region, whose width is parametrised by the critical value of the symmetry breaking field (i.e.~quark mass) $H_c$.
The data are consistent with $O(2)$ scaling, modified by a regular (non-scaling) term, and under variation of the largest quark mass
taken into account in the fit. By contrast, $Z(2)$ scaling associated with the boundary of a small first-order region does not
describe the data. Note that this analysis is complementary to the previous ones, as it never sees an explicit first-order transition,
nor any trace of $Z(2)$ scaling associated with the endpoint of a first-order region. On the contrary, it is directly consistent with 
a second-order transition in the $\nf=3$ chiral limit.  
Similar to the $\nf=2+1$ case, the satisfactory scaling can be used to extrapolate the pseudo-critical temperature
to the chiral limit and one obtains 
\beq
T_c(\nf=3,\nt=8)=98(6) \;\mbox{MeV} 
\eeq
 for this lattice spacing, with even smaller values expected once the continuum limit
is taken, for details see \cite{Dini:2021hug}.  

Finally, the $\nf=3$ situation is also under investigation with domain wall fermions. These have good chiral symmetry even at finite lattice spacing,
so that one may expect significantly smaller cutoff effects on the symmetry restoring transition.
Simulations with the quark mass corresponding to the phyical $m_{u,d}$ quarks are so far fully
consistent with an analytical crossover~\cite{Zhang:2022kzb,Zhang:2024ldl,Zhang:2025vns,Zhang:2026zpa},
 and thus agree with the results reported above.

\subsubsection{Continuum investigations for varying $\nf$}

In order to understand the apparent conflict between the lattice results and the predictions from \cite{Pisarski:1983ms}, several 
new continuum investigations were undertaken. In particular, the Landau-Ginzburg-Wilson approach with effective theories for
the chiral order parameter was revisited in~\cite{Fejos:2022mso} for the $\nf=3$ theory, with two changes 
compared to \cite{Pisarski:1983ms}. In three dimensions, $\phi^6$-operators are perturbatively renormalisable, and thus marginal
in a renormalisation group sense. Therefore all chirally 
invariant combinations of the order parameter up to that order should be included
in the effective action. This extends the linear sigma models considered before to a wider class with more terms. 
Evaluating these effective theories with FRG methods 
instead of the epsilon expansion produces an additional fixed point, which is IR-stable provided the anomalous $U(1)_A$ is
sufficiently restored at the critical temperature,  and thus consistent with a second-order chiral transition for $\nf=3$.  
The study was later extended to the more general case of $SU(\nf)\times SU(\nf)$ symmetry by \cite{Fejos:2024bgl}. 
The finding is that for $\nf\geq 5$  infrared-stable fixed points exist, resulting in a second-order chiral transition independent 
of the fate of the anomaly, which is fully
consistent with the lattice results from~\cite{Cuteri:2021ikv}. On the other hand, for $\nf=2-4$ a vanishing $U(1)_A$ anomaly 
is required to allow for a second-order chiral transition, according to~\cite{Fejos:2024bgl}. 

Further works employing Landau-Ginzburg-Wilson effective theories discuss possible scenarios which meet the conditions for a second-order
chiral transition for the case of $\nf=3$. \cite{Pisarski:2024esv} point out that, besides the 't Hooft determinant, the 
effective action contains a tower of other anomalous couplings which are of higher order in the order parameter field and usually get
neglected, but whose coefficients could contain factors of the chiral condensate and thus overwhelm the determinantal terms at low termperatures,
 while
at high temperature it would have to be the opposite. This would open the possibility for all anomalous couplings to vanish
at $T_c$, indeed producing a second-order transition in a worked-out extended linear sigma model by \cite{Giacosa:2024orp}. 
Finally, a fully non-perturbative and model-independent study using numerical conformal bootstrap methods by \cite{Kousvos:2022ewl}
confirms the possibility of an infrared-stable fixed point for theories with a global $U(3)\times U(3)$ symmetry (i.e.~the case
with restored anomaly). It would be most valuable to have a similar study for $SU(3)\times SU(3)$.

Quite generally, without intricate matching calculations model-independent studies can neither tell us how QCD maps into the 
low energy effective theory, nor the values and relative importance of the different effective  
couplings. Ultimately, there is \textit{only one} correct effective low energy action to describe the chiral phase transition in the massless limit,
and perhaps one day it will be known from renormalisation group studies in QCD. On the other hand, investigations of Landau-Ginzburg-Wilson
effective theories can alert us to potential contradictions or even rule out specific scenarios. 
At present, all modern low energy effective theory studies are consistent with the results found from the direct functional or lattice QCD
investigations, albeit with different conclusions regarding the role of the axial anomaly: for $\nf=2,3$ effective theory investigations appear to generally
require vanishing anomaly at $T_c$ in order to allow for a second-order transition, see \cite{Fejos:2022mso,Fejos:2024bgl}, whereas the FRG calculations in 
QCD are consistent with 
3D $O(4)$ behaviour and the anomaly restoring only at a higher temperature, see \cite{Braun:2023qak,Braun:2020mhk}.
\begin{figure}[t]
\centering
\includegraphics[width=0.4\textwidth]{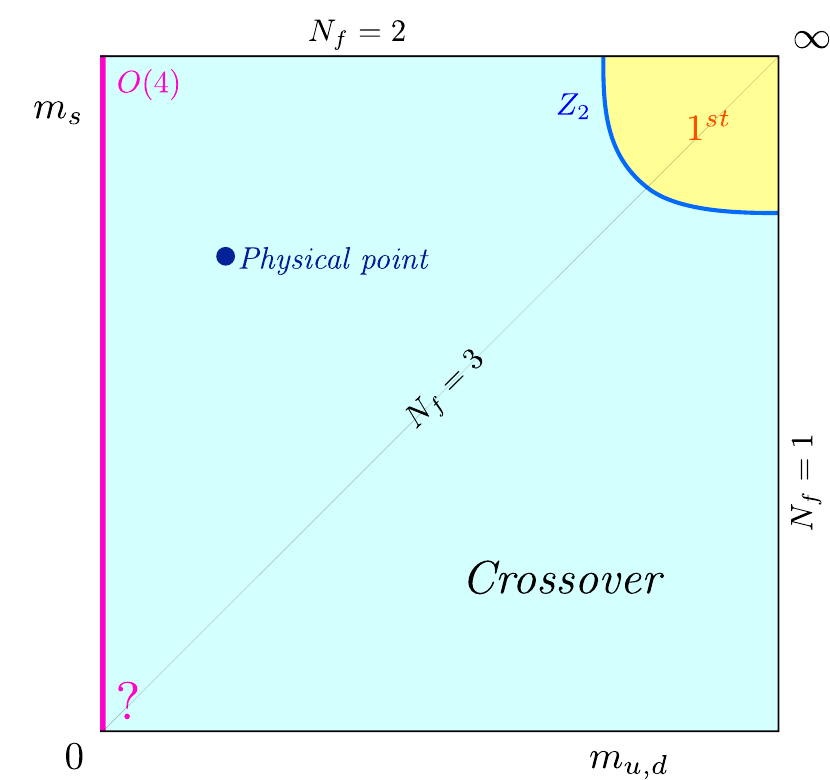}
\caption[]{Columbia plot in the continuum, consistent with all existing lattice results and functional 
investigations, as explained in the text. The question mark on the lower left indicates that the universality class for the
$\nf=3$ chiral limit is currently still undetermined. From~\cite{Cuteri:2021ikv}.}
\label{fig:continuum}
\end{figure}

\subsection{The Columbia plot in the continuum}

A summary of the results collected in this section is:
\begin{itemize}
\item 
All first-order chiral phase transitions seen explicitly in simulations on coarse lattices turn into continuous transitions with diminishing lattice
spacings before the continuum limit is reached. 
\item  
Highly improved staggered actions reaching down to a third of the physical pion mass and chirally symmetric lattice actions
reaching down to physical pion masses see only analytic crossovers in direct simulations.
\item  
The scaling of the magnetic equation of state from highly improved staggered actions is consistent with $O(2)$ (the reduced staggered chiral symmetry)
transition, both for $\nf=2+1$ with $m_s^\mathrm{phys}$ and $\nf=3$.

\item 
Non-perturbative functional studies of QCD in the continuum show quantitative agreement in critical temperatures to better than 12\%
with the lattice at the lightest quark masses available. 
The FRG can bridge the gap to the chiral limit. A second-order chiral transition is found by FRG and DSE for $\nf=2+1$ with $m_s^\mathrm{phys}$,
and by DSE for all strange quark masses.
  
\item Model-independent studies of Landau-Ginzburg-Wilson effective theories and numerical conformal bootstrap methods confirm the possibility of
a second-order transition for a global $U(3)\times U(3)$ chiral symmetry. The case of $SU(3)\times SU(3)$ remains open.
\end{itemize}
\vspace*{0.3cm}

Altogether this suggests the Columbia plot shown in \fig\ref{fig:continuum}, with~ a second-order chiral phase transition 
along the $m_{u,d}=0$ limit, for all values of the strange quark mass. Note however, that 
 the universality class of a large portion of these second-order transitions remains open to date. From the two-flavour upper left corner down to 
 the physical strange quark mass, the scaling observed on the lattice by \cite{Kaczmarek:2020err} as well as in FRG studies of \cite{Braun:2023qak} is
 consistent with $O(4)$. However, the chiral symmetry is larger
 for the $\nf=3$ case in the lower left corner, with universality class likely $U(3)\times U(3)$ or $SU(3)\times SU(3)$. 
 One would then expect critical exponents to smoothly cross 
 from one set of values to 
 another (so far unknown) set along the second-order~line. Finally, note that this form of the Columbia plot rules out the scenario (b) for the phase diagram 
 in \fig\ref{fig:chpd}.

\section{The Columbia plot with chemical potential \label{sec:mu}}

\begin{table}[b]
\centering
\begin{tabular}{ccc}
\toprule
 \boldmath{$\kappa_2(m_{u,d}^\mathrm{phys},m_s^\mathrm{phys})$} & \textbf{Action} & \textbf{Ref.} \\ 
\midrule
0.0158(13) & \mbox{imag.}\,$\mu$, \mbox{stout-smeared staggered}& \mbox{\cite{Bellwied:2015rza}} \\
0.0135(20) & \mbox{imag.}\, $\mu$, \mbox{stout-smeared staggered}& \mbox{ \cite{Bonati:2018wdn} }\\
0.0145(25) & \mbox{Taylor, stout-smeared staggered} & \mbox{ \cite{Bonati:2018wdn,Bonati:2018nut}} \\
0.016(5) & \mbox{Taylor, HISQ} &\mbox{ \cite{HotQCD:2018pds}}\\
\bottomrule
\end{tabular}
\caption{\label{tab:kappa} Summary of continuum-extrapolated values for $\kappa_2$ in Equation (\ref{eq:tc_mu}). From \cite{Philipsen:2021qji}.}
\end{table}
In the next step, we wish to understand how the thermal phase transitions are affected
by a chemical potential $\mu$ for quark (or $\mu_B=3\mu$ for baryon) 
number. 
Because~of $CP$-invariance, the~QCD partition function is an even function of the chemical potential $Z(\mu)=Z(-\mu)$. 
Here it is interesting to also consider
imaginary chemical potential, $\mu=i\mu_i$  with $\mu_i\in \mathbb{R}$. While this represents an unphysical situation, imaginary chemical
potential does not induce a sign
problem and thus can be simulated on the lattice without difficulty, see \cite{Alford:1998sd}. This can be exploited to extract various 
properties of the phase diagram 
at sufficiently small real $\mu$ by analytic continuation. 
For example, the (pseudo-)critical temperature can be Taylor expanded
\beq
\frac{T_{pc}(\mu_B)}{T_{pc}(0)}=1-\kappa_2(m_{u,d},m_s)\left(\frac{\mu_B}{T_{pc}(0)}\right)^2+\ldots,
 \label{eq:tc_mu}
\eeq
and the coefficients determined by fitting simulation results obtained at imaginary chemical potential following \cite{deForcrand:2002hgr,DElia:2002tig},
or alternatively by direct calculation as derivatives taken at $\mu_B=0$, \cite{Allton:2002zi}. 
For physical quark masses there are continuum extrapolated results for
$T_{pc}(0)=156.5(1.5)$ MeV from \cite{HotQCD:2018pds}, as well as for the curvature of the crossover line, Table \ref{tab:kappa}, while the next-to-leading
coefficient is consistent with zero at the current accuracy. This is remarkable: up
to $\mu_B\;\;\lsi \;\;3T$ the dependence of thermodynamic quantities on chemical potential is rather weak and 
accurately described by a leading-order term of the Taylor series in chemical~potential.

\begin{figure}[t]
\vspace*{-0.5cm}
\centering
\includegraphics[width=0.37\textwidth]{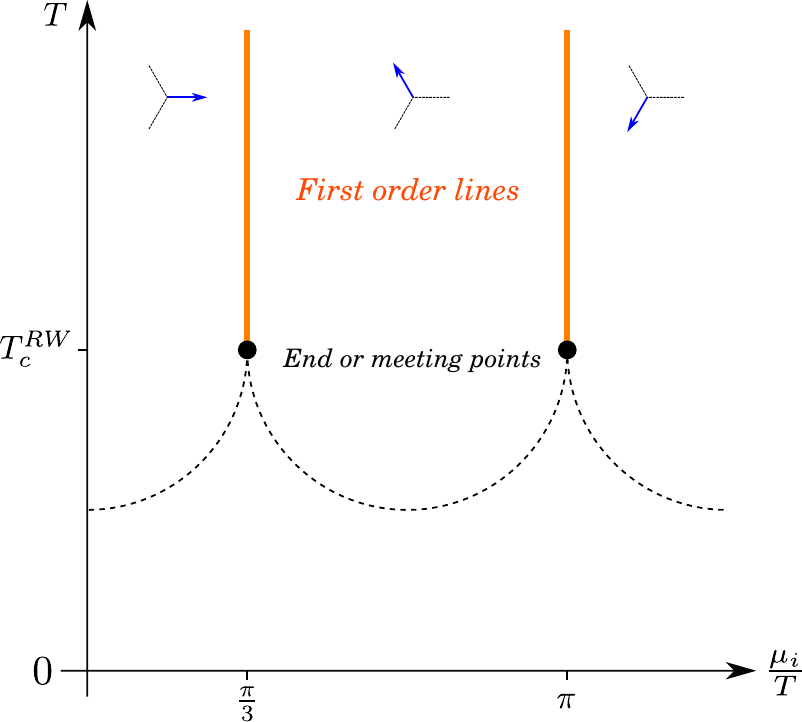}\hspace*{2cm}
\includegraphics[width=0.37\textwidth]{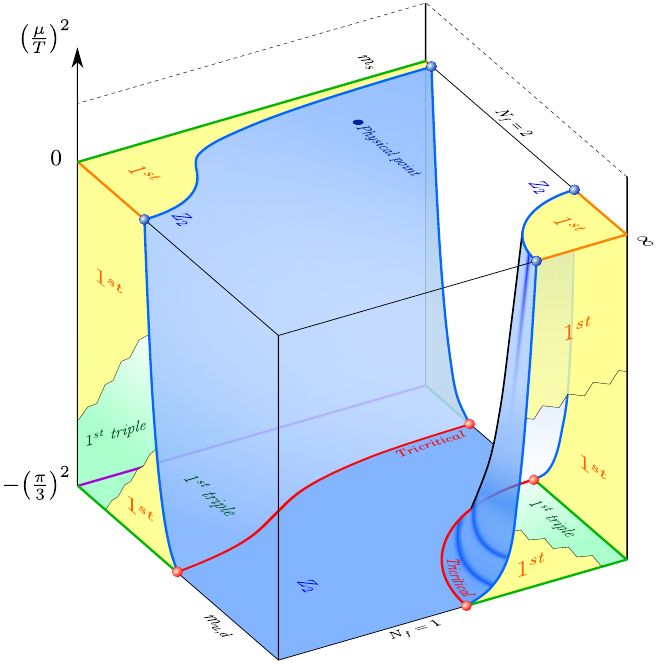}
\caption[]{\textbf{Left}: The QCD phase diagram at imaginary chemical potential. Vertical lines mark first-order transitions between different
center sectors, the~dotted lines are the analytic continuation of the thermal 
transitions at real $\mu$, whose nature depends on the quark masses. From~\cite{Cuteri:2015qkq}.
\textbf{Right}: Columbia plot with chemical potential as observed on coarse lattices. 
The bottom plane corresponds to the first center-transition. From~\cite{Philipsen:2016swy}.
}
\label{fig:rw_pd}
\end{figure}
Combining this with the results on the Columbia plot at zero density and the associated critical temperature $T_c(0,m_s^\mathrm{phys})$ from table
\ref{tab:tc}, one can derive a bound on the location of a possible critical endpoint in the physical QCD phase diagram. If the QCD phase diagram
near the chiral limit $m_{u,d}=0$ looks as in  \fig\ref{fig:chpd}, the critical endpoint is reached by moving along the crossover line \eq(\ref{eq:tc_mu}).
The hierarchy of temperatures in \eq(\ref{eq:t-order}) then implies a minimal $\mu_B$ for the endpoint, c.f.~\cite{Philipsen:2021qji},
\beq
T_\mathrm{cep}(m_{u,d}^\mathrm{phys},m_s^\mathrm{phys},\mu_B^\mathrm{phys})\; \;<\;\;T_c(m_{u,d}=0, m_s^\mathrm{phys}, \mu_B=0)\quad \Rightarrow \quad
\mu_B^\mathrm{cep} \;\; \gsi \;\; 3.1 \; T_{pc}(0) \approx 485\;\mbox{MeV}.
\eeq

At imaginary chemical potential, there is an exact global center symmetry of the partition function 
for~arbitrary fermion masses, as shown by \cite{Roberge:1986mm},
\beq
Z\left(T,i\frac{\mu_i}{T}\right)=Z\left(T,i\frac{\mu_i}{T}+i\frac{2\pi n}{3}\right), \quad n=0,1,2.
\eeq
Thus, as~imaginary chemical potential is increased, the theory
cycles through 
the $3$ center sectors, which are distinguishable by the phase of the Polyakov loop, whereas the thermodynamic functions are invariant under a shift between sectors. This is sketched schematically in \fig\ref{fig:rw_pd} (left). 
The order parameter distinguishing the center sectors is the imaginary part of the Polyakov loop.
The~boundaries between center sectors, located
at $(\mu/T)_c=\pm i(2n+1)\pi /3$ with $n=0,1,2,\ldots$, 
consist of first-order transitions
for high temperatures and crossovers for low temperatures, see \cite{Roberge:1986mm,deForcrand:2002hgr}.

Varying $T$ at fixed imaginary chemical potential, the~analytic continuation of the QCD thermal transition is crossed,
and for imaginary chemical potential bends upwards.
The order of the thermal transition depends on the quark mass configuration, as~discussed in the previous sections.
For sufficiently heavy quarks, in the upper right corner of the Columbia plot, there is a first-order center or deconfinement transition in
temperature. In this case the thermal and center sector transition lines
meet up in a triple point, which marks a three-phase coexistence between two phases of the Polyakov loop and their
average.
On the other hand, for lighter quarks the thermal transition is a crossover, and the Roberge-Weiss center transition ends in a critical endpoint 
with 3D Z(2) (i.e.~Ising) universality. 
The boundary between these cases, corresponding to specific quark mass values, is marked by a tricritical 
point, see \cite{deForcrand:2010he}. Particularly interesting is the interplay of the center and chiral symmetries in the case
of light or massless quarks. Since the transitions driven by temperature and imaginary chemical potential are related to 
different symmetries in this case, it is not a priori clear whether the transition lines join, as indicated in the figure, but this is what current 
results indeed suggest.   

\begin{figure}[t]
\includegraphics[width=0.33\textwidth]{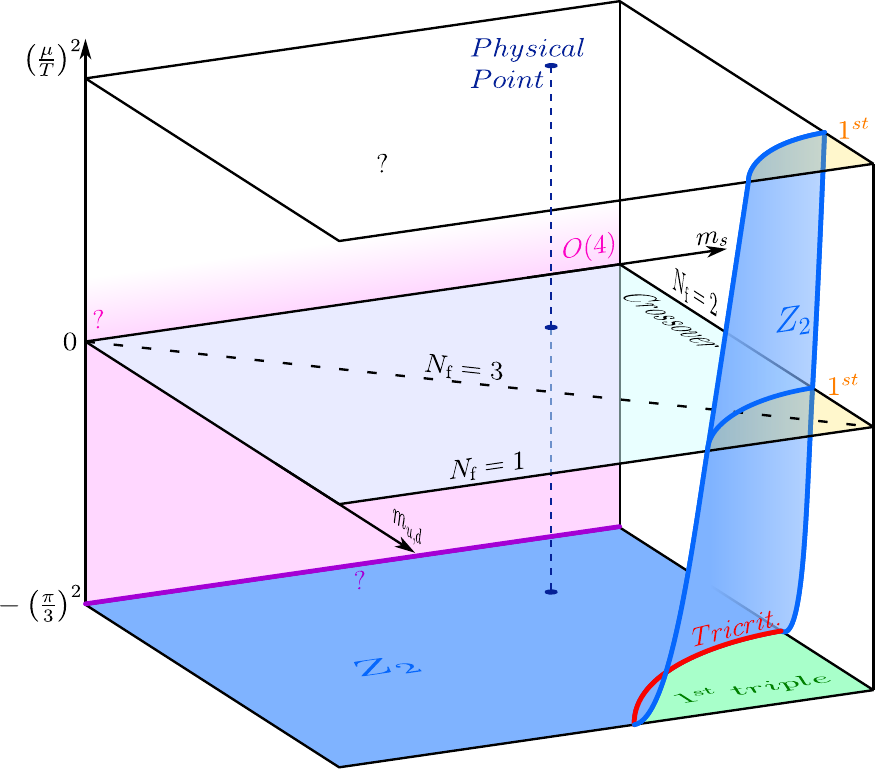}
\includegraphics[width=0.35\textwidth]{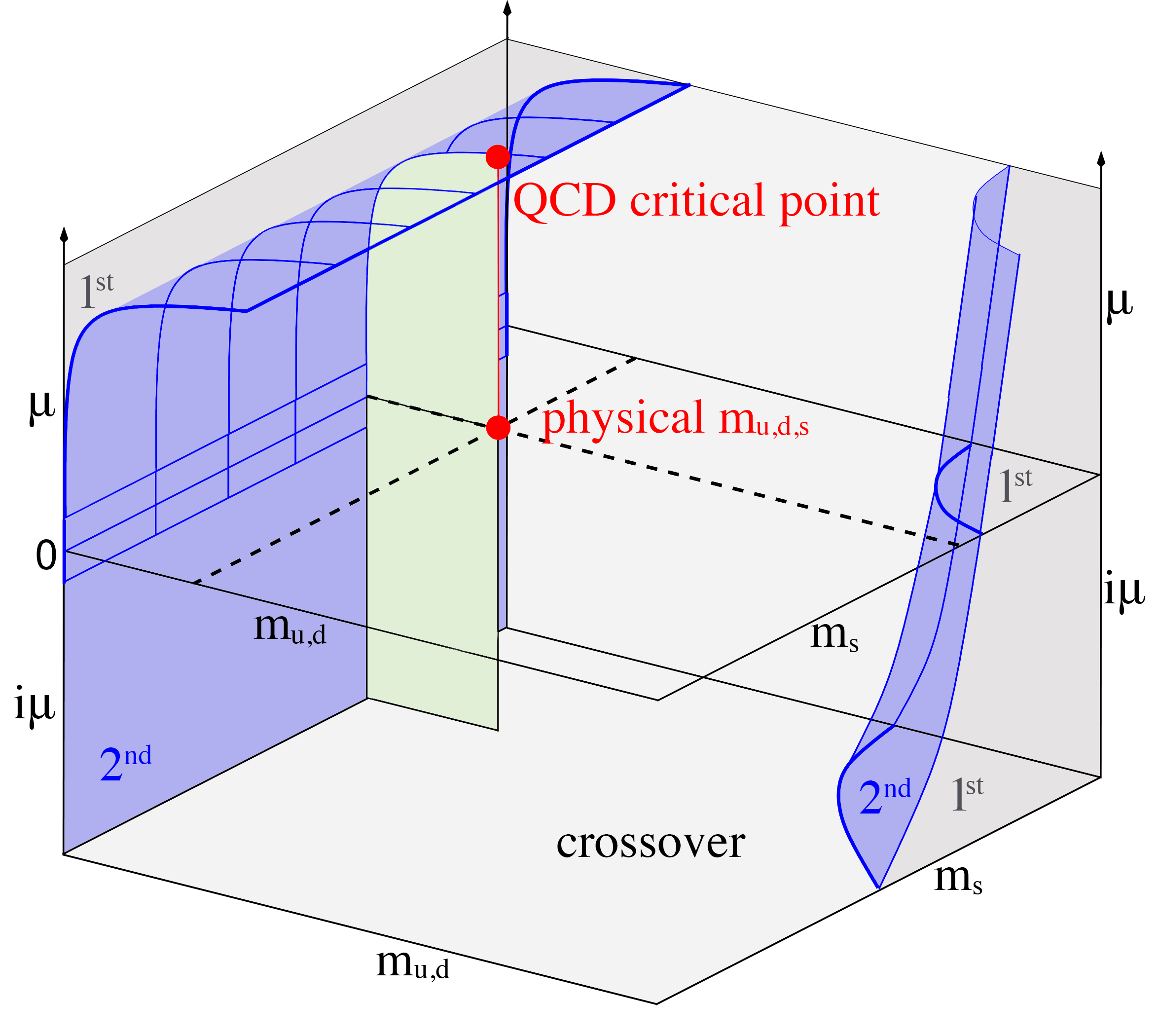}\hspace*{0.5cm}
\includegraphics[width=0.3\textwidth]{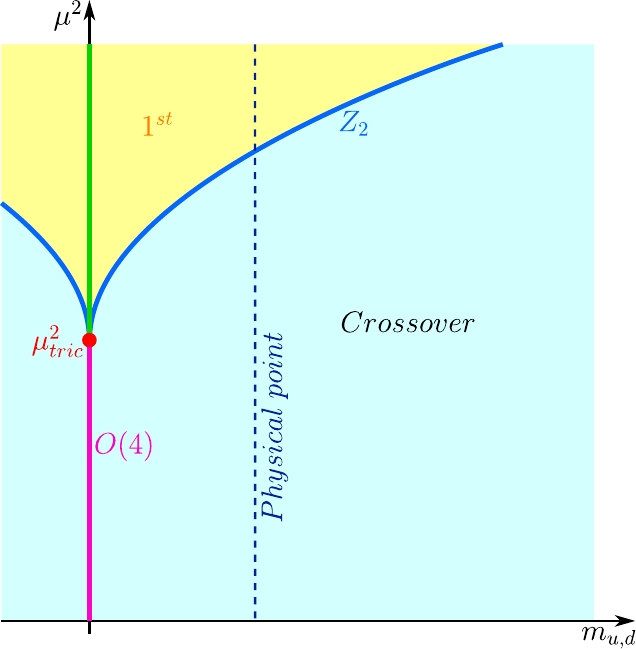}
\caption[]{\textbf{Left}: The Columbia plot for imaginary and vanishing chemical potential according to lattice and DSE results.
From~\cite{DAmbrosio:2025ldv}.
\textbf{Middle}: Columbia plot for all chemical potentials according to DSE results. From~\cite{Bernhardt:2025fvk}.  
\textbf{Right}: Possible scenario for the slice $m_s=m_s^\mathrm{phys}$, which allows 
        for the existence of a first-order chiral transition with critical endpoint in the QCD phase diagram. From~\cite{DAmbrosio:2025ldv}.
}        
\label{fig:3dcolumbia}
\end{figure}

As for zero chemical potential, these different situations and their quark mass dependence can be included in the Columbia plot, which 
then gets extended into a third dimension. 
Labelling the third axis
by $(\mu/T)^2$, both real and imaginary chemical potential can be discussed.  
An early example representing the situation on coarse lattices with unimproved actions 
is shown in \fig{\ref{fig:rw_pd} (right), which represents the extension of the version from \fig\ref{fig:columbia} (left) to finite chemical potentials. 
The $Z(2)$-critical boundaries separating first-order transitions from the crossover region now
sweep out critical surfaces. 
In the first Roberge-Weiss plane at $\mu/T=i\pi/3$, these terminate in
tricritical lines, see \cite{deForcrand:2010he}.
All of these structures have been established explicitly, 
for unimproved staggered fermions in \cite{deForcrand:2010he,Bonati:2010gi}, as well as for 
unimproved Wilson fermions in \cite{Philipsen:2014rpa}. However, once again these boundaries are strongly cutoff dependent.

\subsection{The deconfinement transition}

In the presence of heavy quarks only,  one
can expand the fermion determinant in inverse quark mass and, after~an additional resummed strong coupling expansion, 
an effective lattice theory was constructed in \cite{Fromm:2011qi}, which displays a much weaker sign problem
than the full lattice theory.
On $\nt=4, 6$ lattices \cite{Pham:2021ftz} show  it to quantitatively reproduce the $Z(2)$ deconfinement critical line at $\mu=0$, which was
discussed in \sect\ref{sec:heavy}.
In addition this effective theory can be simulated at finite chemical potential, both imaginary and real.
The tricritical line in the Roberge-Weiss plane dictates the deconfinement critical surface to emanate from it by tricritical scaling,
\beq
\frac{m_c(\mu)}{T}=\frac{m_c(0)}{T}+K \Big[\Big(\frac{\pi}{3}\Big)^2+\Big(\frac{\mu}{T}\Big)^2\Big]^{2/5}\;,
\eeq
where now the deviation of the chemical potential from the Roberge-Weiss plane is the center symmetry-breaking
scaling field. This scaling behaviour is confirmed numerically in  \cite{Fromm:2011qi} and, even at the leading order denoted here, 
found to extend far into the range of real chemical potentials, as shown in \fig\ref{fig:tric} (left). 
The same observations are made with functional methods in \cite{Fischer:2014vxa},
except for  the quantitative difference regarding the size of the first-order region, as discussed already in~\sect\ref{sec:heavy}.
While thus neither a continuum limit nor full control over functional truncations are available yet, the observed stability of the emerging picture 
under variations of the lattice spacing and across different non-perturbative methods strongly suggests, that these will
mainly affect the precise location of the identified cone of first-order phase transitions, but not its qualitative behaviour. 

The main conclusion here is that the region of first-order deconfinement transitions continuously 
shrinks with real chemical potential towards the quenched theory. This implies that the true, non-analytic 
chiral and center symmetry phase transitions remain 
widely separated for all chemical potential values.
\begin{figure}[t]
\centering
\includegraphics[width=0.41\textwidth]{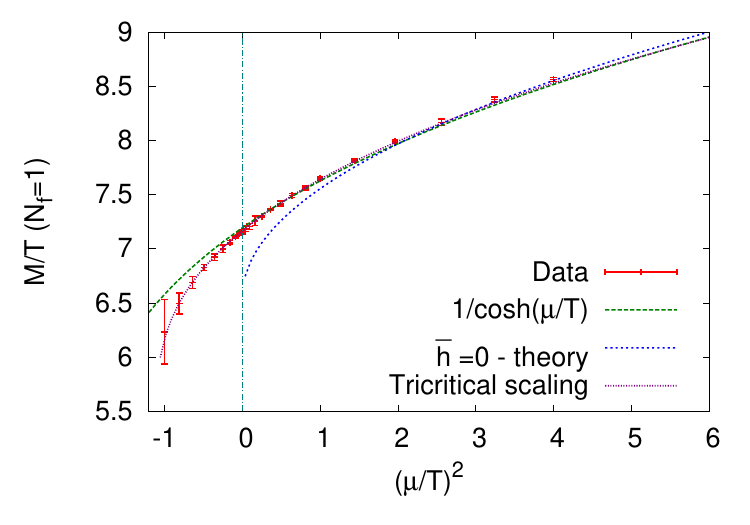}\hspace*{1cm}
\includegraphics[width=0.4\textwidth]{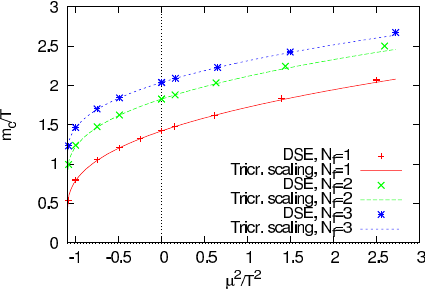}
\caption[]{
Deconfinement critical line separating first-order transitions (above) from crossover (below)
from simulations of a heavy quark  effective lattice theory, from \cite{Fromm:2011qi} (left), and functional methods applied to 
full QCD, from \cite{Fischer:2014vxa} (right).
}
\label{fig:tric}
\end{figure}

\subsection{The chiral transition}

For unimproved Wilson and staggered discretisations on $\nt=4,6$, the~3D Columbia plot looks as in  
 \fig\ref{fig:rw_pd} (right), with~the region of first-order chiral phase transitions getting wider in the imaginary
 $\mu$ direction. Initially, a lot of effort went into determining the curvature of the chiral critical 
 surface, see \cite{deForcrand:2006pv,deForcrand:2007rq,deForcrand:2008vr,Jin:2015taa}. The question is whether the chiral critical surface
 sweeps over the physical quark mass configuration, where it would represent a finite density critical point. However, more recent
investigations on a sequence of finer lattices provide the same picture as at zero chemical potential, as summarised in \fig\ref{fig:immu}.
The left figure shows the location of selected points pertaining to the chiral tricritical line in the Roberge-Weiss plane (i.e.~the left red line in \fig\ref{fig:rw_pd}), 
 and reveals the same trend as already seen in lattice studies  
at $\mu=0$: the chiral tricritical line moves towards
smaller quark masses with diminishing lattice spacing, both for unimproved staggered fermions in \cite{Philipsen:2019ouy} and 
unimproved Wilson fermions in \cite{Cuteri:2015qkq}. 
Figure~\ref{fig:immu} (right) shows simulation results from \cite{DAmbrosio:2025ldv} using unimproved staggered actions analogous to \fig\ref{fig:nf_columbia} (right), 
but this time for a fixed value of imaginary chemical potential, $\mu/T=i 0.81\pi T/3$~.  
This value should be large enough to show
a clear effect of chemical potential, while remaining away from the Roberge-Weiss plane to avoid interference with that criticality. 
The figure shows
the change of the first-order chiral transition to a continuous one for $\nf=4,5,6$ unimproved staggered quarks in a tricritical point before the 
continuum limit is reached, just as is the case for $\mu=0$. 

Once more this is consistent with results obtained using highly improved actions.
For stout-smeared staggered fermions employed in \cite{Bonati:2018fvg} as well as HISQ actions used in \cite{Cuteri:2022vwk}, a first-order region in the Roberge-Weiss plane cannot be detected when starting from the physical point and
reducing the light quark masses down to $m_\pi\sim 50$ MeV, even on coarse $N_\tau=4$ lattices.
Rather, \fig\ref{fig:rw_scale} (left) shows 
second-order $Z(2)$ scaling for the Roberge-Weiss~endpoint for the smallest quark masses considered, which means the chiral
transition is a crossover down to those light quark masses. 
\begin{figure}[t]
\centering
\includegraphics[width=0.52\textwidth]{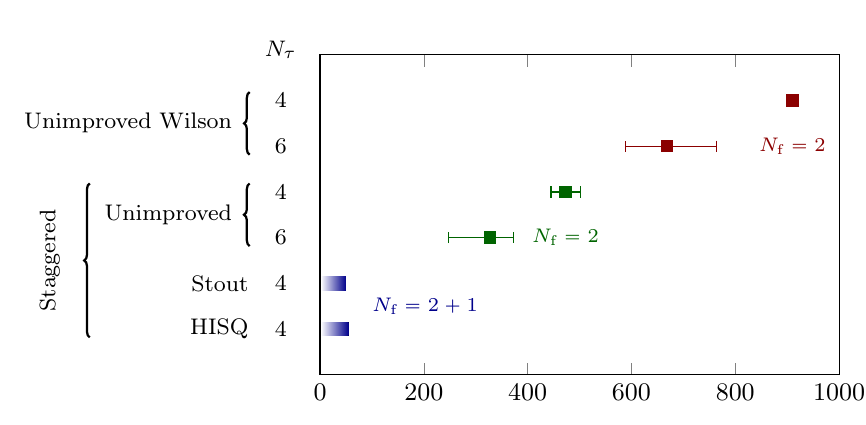} \hspace*{1cm}
\includegraphics[width=0.33\textwidth]{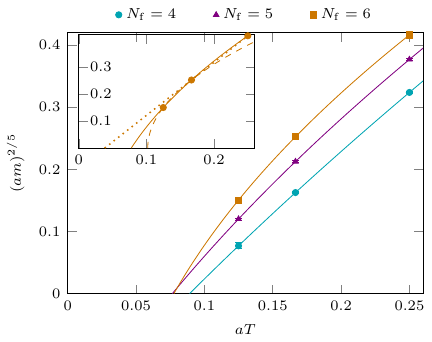}
\caption[]{\textbf{Left}: 
Tricritical pion mass values delimiting the first-order 
chiral region in the RW-plane from different discretisations. From~\cite{Philipsen:2019ouy}. 
\textbf{Right}: 
The chiral critical line separating crossover (above) from first-order (below) transitions for unimproved staggered fermions on $\nt=4,6,8$ 
lattices at imaginary $\mu=i 0.81 \pi T/3$. The inset shows LO or NLO tricritical extrapolations. From~\cite{DAmbrosio:2025ldv}.
}
\label{fig:immu}
\end{figure}
\begin{figure}[t]
\centering
\includegraphics[width=0.33\textwidth]{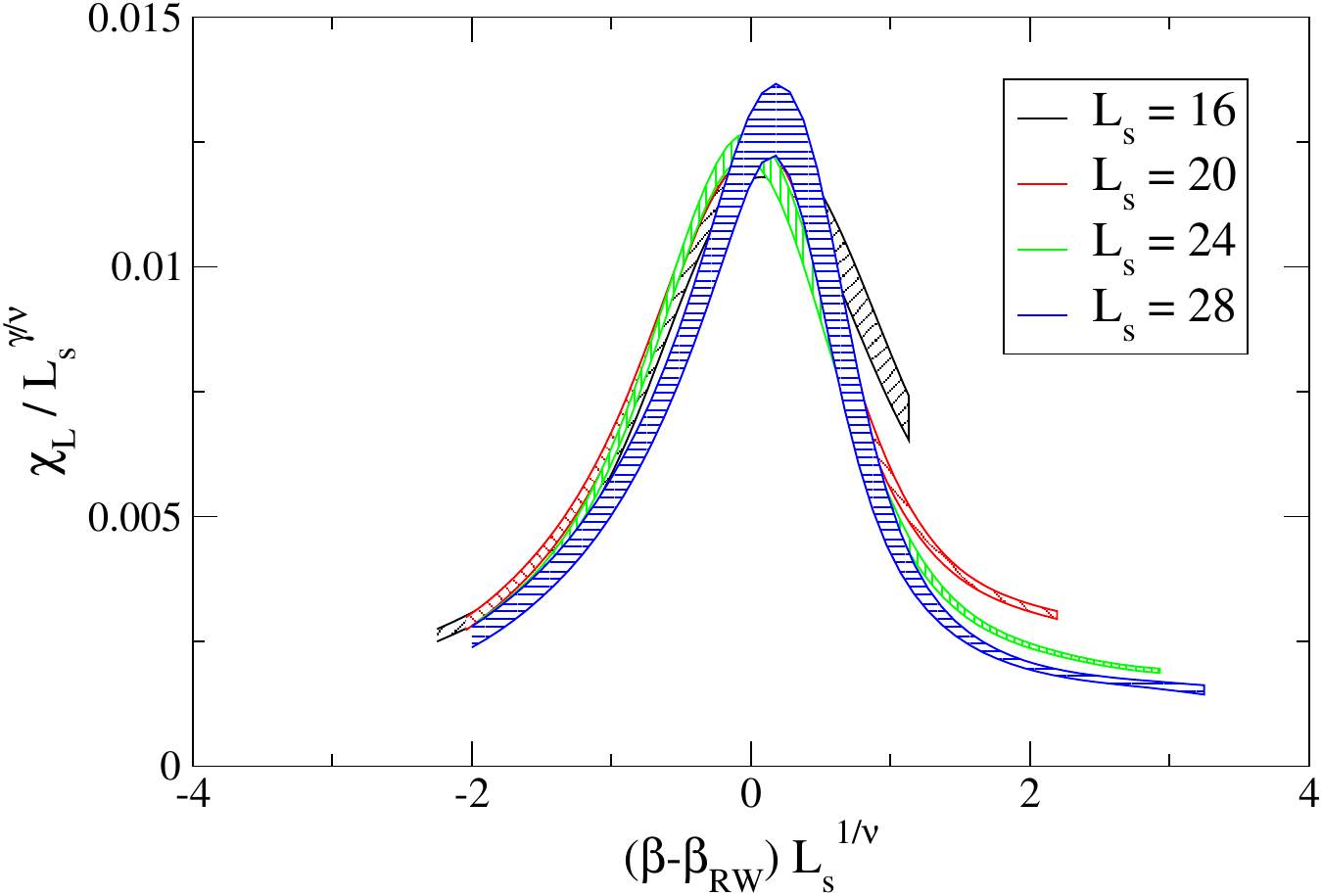}\hspace*{0.2cm}
\includegraphics[width=0.33\textwidth]{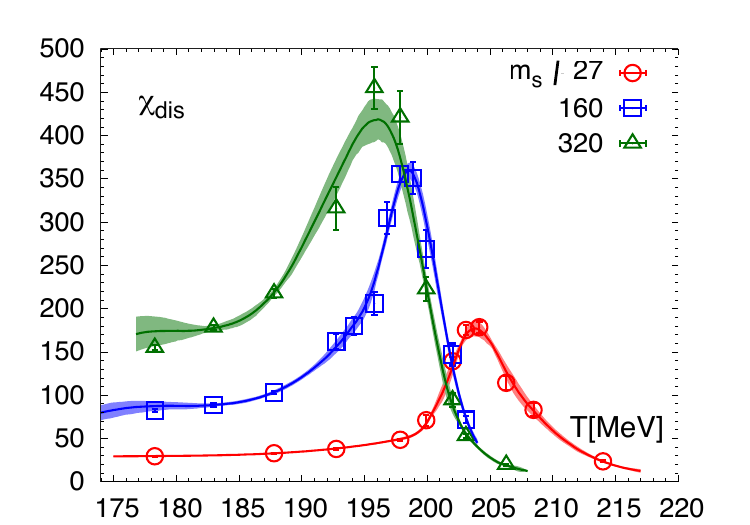}\hspace*{0.2cm}
\includegraphics[width=0.31\textwidth]{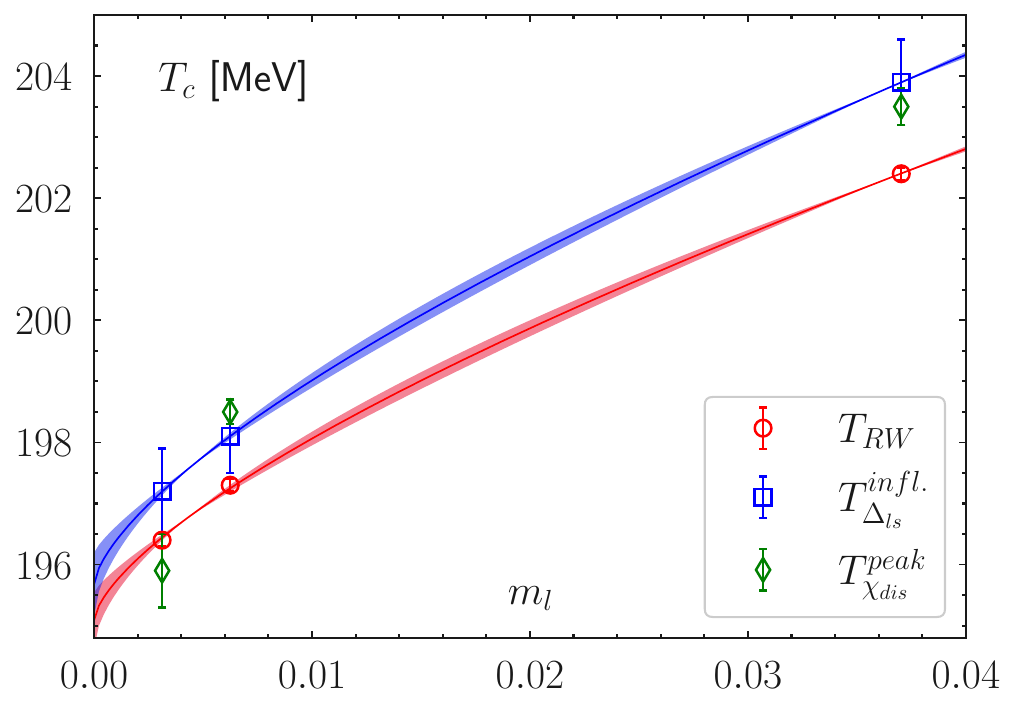}
\caption[]{\textbf{Left}:  Finite size scaling of the Polyakov loop susceptibility with 3D $Z(2)$ exponents for stout-smeared staggered fermions with 
$m_{PS}\approx 50$ MeV and $(m_{l}/m_s)_\mathrm{phys}$ on $N_\tau=4$ in the RW-plane. From~\cite{Bonati:2018fvg}.
\textbf{Middle}: Disconnected chiral susceptibility  from HISQ 
on $32^3\times 4$ for light quark masses expressed in units of the strange quark mass. From~\cite{Cuteri:2022vwk}.
\textbf{Right}: 
Quark mass dependence of the critical temperatures for the RW endpoint (red band, determined by peaks in the susceptibility of 
the imaginary part of the Polyakov loop), and for the chiral phase transition (blue band,  obtained from 
the inflection point of chiral condensate) on lattices of size $32^3\times 4$. From~\cite{Cuteri:2022vwk}.
}
\label{fig:rw_scale}
\end{figure}
On the other hand, in the chiral limit, $m_{u,d}=0$, there must be a true phase transition for any chemical potential, real or imaginary.
Indeed, as~the light quark mass is decreased the peak height of the chiral susceptibility at the crossover rises, and thus a  
chiral transition is building up, as the chiral susceptibility in \fig\ref{fig:rw_scale} (middle) illustrates.
Note once again the analogy with the situation at  $\mu=0$, cf.~\fig\ref{fig:2+1_scaling}.

It is now interesting to consider the interplay between the center and chiral dynamics
in the Roberge Weiss plane, since these are independent symmetries with~a $Z(2)$ universality of the Roberge-Weiss endpoint
and a larger, $O(4)$-like universality along the chiral transition line. The peak locations of the Polyakov loop and chiral susceptibilities
provide the (pseudo-)critical temperatures for the Roberge-Weiss and chiral transitions, respectively. Their extrapolation 
in light quark mass, shown in \fig\ref{fig:rw_scale} (right), suggests that these transitions indeed coincide in the Roberge-Weiss plane,
as sketched in \fig\ref{fig:rw_pd} (left), 
but so far no continuum limit has been taken. If these lines really do meet in the continuum and chiral limits, then
their junction might also be~multi-critical. 
In summary, from~the available lattice results for $\mu=0$ and imaginary chemical potentials $\mu=i0.81\pi T/3, i\pi T/3$ together, we must conclude 
that the entire region of first-order transition observed on coarse lattices 
disappears in the continuum limit. 

Imaginary chemical potential is also accessible in the functional DSE approach in the continuum directly, 
including the chiral limit, in contrast to the lattice investigations. 
For the truncation used in~\cite{Bernhardt:2023hpr}, it was demonstrated 
that the chiral critical surface is indeed analytic around $\mu_B=0$, and stays at strictly zero light quark mass for small chemical potentials, 
$|\mu_B|\leq 30$ MeV. With a less refined truncation, the study can be extended to imaginary chemical potentials down to the Roberge-Weiss plane, 
and is again fully consistent 
witth the lattice results as shown in \cite{Bernhardt:2025fvk}}.
For imaginary chemical potential 
the Columbia plot then looks as in \fig\ref{fig:3dcolumbia} (left), where the chiral critical surface
is the $(m_s,\mu)$-plane in the light quark chiral limit, $m_{u,d}=0$. Imaginary chemical potential thus does not appear to change the order
of the chiral phase transition, which for any explicit symmetry breaking, $m_{u,d}>0$,  gets smoothed immediately
to an analytic crossover. Until here, the Columbia plot is consistent with phase diagrams \fig\ref{fig:chpd} (a) or (c).

On the other hand, the DSE approach can also be applied to real chemical potential. \cite{Bernhardt:2025fvk} predict the chiral critical 
surface to bend away from the chiral limit
at sufficiently large real chemical potentials, albeit with caveats concerning the precise $\mu$-values where this happens. This is due
to a less refined truncation compared to that used for $\mu=0$. The situation is sketched schematically in 
\fig\ref{fig:3dcolumbia} (middle). Such a bending of the chiral critical surface is a necessary condition to be consistent with the existence of a
critical point for physical quark mass values, which is also predicted by various functional studies, see \cite{Fischer:2018sdj,Gao:2020fbl}.
An analytic function which is constant over a finite range of its variables, such as the critical quark mass
$m_{u,d}^c(\mu^2,m_s)=0$ in this case, is constant on its entire domain of analyticity. 
For this reason, a  bending of the chiral critical surface requires non-analytic behaviour of the surface itself, as sketched in \fig\ref{fig:3dcolumbia} (right)
for the slice $m_s=m_s^\mathrm{phys}$ of the Columbia plot. This non-analyticity in the chiral limit 
is again a  tricritical point at finite $\mu$, where the nature
of the phase transition changes between first and second order. Such a tricritical point
would correspond to the tricritical point in the phase diagram in \fig\ref{fig:chpd} (c). 

The existence of such a tricritical point  has indeed been conjectured a long time ago, see e.g.~\cite{Halasz:1998qr}, based on 
analogies with various models for the chiral phase transition.  When the strange quark mass is varied, such a point traces
out a tricritical line. Based on low energy effective models and early lattice results, this line was inferred to be continuously 
connected to the tricritical strange quark mass $m_s^\mathrm{tric}(\mu=0)$
in the putative Columbia plot \fig\ref{fig:columbia} (right), for more detailed discussions see \cite{Rajagopal:1995bc,Hsu:1998eu,Stephanov:1998dy,Rajagopal:2000wf}.
However, all presently available lattice data and DSE results  reviewed here point to the Columbia plot in \fig\ref{fig:3dcolumbia}, 
which is incompatible with this particular scenario and 
all low energy models predicting it. 
\begin{table}[H]
\centering
\begin{tabular}{ccc}
\toprule
 \textbf{Lattice method} & \textbf{Bound} \boldmath{$\mu_B^\mathrm{cep}>$} & \textbf{Ref.} \\ 
\midrule
Ordering temperatures \eq(\ref{eq:tc}) & $3.1 T_{pc}(0)$ & \cite{Philipsen:2021qji} \\
Lattice cumulants modeled by cluster expansion  & $\pi T$ & \cite{Vovchenko:2017gkg} \\
Lattice cumulants modeled by Pad\'e  & $2.5 T$ &  \cite{Bollweg:2022rps}\\
Reweighted simulations & $2.5 T$ & \cite{Borsanyi:2021hbk}\\
\midrule
\textbf{Functional methods} & \boldmath{$(\mu_B/T)^\mathrm{cep}\approx 5.5-6$} & \cite{Fu:2019hdw,Gao:2020fbl}\\
&& \cite{Gunkel:2021oya}\\
\bottomrule
\end{tabular}
\caption{\label{tab:mub} Lattice bounds on the location of a possible critical endpoint for physical QCD, and predictions from functional methods}
\end{table}

Unfortunately, it is currently not possible to bound such a tricritical point in the chiral limit with lattice methods. On the other hand,
for physical quark masses one can either reweight ensembles generated at $\mu=0$ along the pseudo-critical line,
or model lattice fluctuations and their cumulants by infinite series and investigate their analytic behaviour. This allows to bound
a singularity caused by a possible critical endpoint, with very consistent results across rather different approaches, see table \ref{tab:mub}. The
singularity predicted by functional methods is well clear of these bounds, but of course it is important to obtain independent checks
in the future.

\section{Concluding remarks}

The last few years have seen considerable progress on the theoretical determination of the QCD phase structure, both at zero and non-zero
baryon density, based on significant advances in non-perturbative computing techniques. On one hand, lattice simulations are now
able to probe pion masses as small as a third of its physical value, and thus get increasingly close to the chiral limit. 
On the other hand, functional approaches 
applied to QCD have developed more refined truncation schemes which allow for quantitative comparisons with lattice results. While
it is not yet fully accurate in all cases, the emerging agreement between these different approaches to QCD is unprecedented. Furthermore, low
energy effective theories constructed by symmetry principles can now be investigated with similarly improved or newly developed 
non-perturbative methods. 

At zero chemical potential, the Columbia plot expected for $\nf=2+1$ QCD has undergone a significant change compared to its first inception. 
All results by all approaches 
covered in this review are 
consistent with the Columbia plot shown in \fig\ref{fig:continuum}, with a second-order chiral phase transition in the limit of massless 
$u,d$-quarks and a crossover
for any non-vanishing light-quark mass, independent of the strange quark mass. 
While the lattice cannot operate in the chiral limit directly, and functional or
effective theory methods cannot get rid of all truncations, the loopholes are getting smaller
and it would take some conspiracy of complementary systematic
errors to evade this qualitative picture. Much less certain are the precise universality classes involved, and the size of the scaling region
in non-vanishing light-quark mass. 
When imaginary chemical potential is added, there is similar agreement between staggered lattice discretisations and DSE methods. The 
Columbia plot remains entirely unchanged, i.e.~imaginary chemical potential has no influence on the order of the transition. 
These results have inspired \cite{Chen:2026jla} to the conjecture of a conformal manifold for QCD in the chiral limit which, if it exists, would explain
the fact that neither imaginary chemical potential nor flavour number changes the second-order nature of the chiral phase transition. 
 
 On the other hand, at real chemical potential the lattice cannot simulate directly, but only supply lower bounds for the chemical potential
 of a possible critical endpoint.  By contrast, functional methods do apply at real chemical potential and predict a critical chemical potential,
 duly larger than the lattice bounds, where the dynamics changes and a true phase transition is expected. However, the parametric dependence
 of this point is different from historical model expectations, and may well imply more exotic forms of strongly interacting matter. While still no genuine
 solution to the lattice sign-problem is in sight, the progress on the Columbia plot with its increasing interplay 
 between non-perturbative functional and lattice methods
 raises the hope that we are finally getting closer to unveiling the QCD phase diagram.

\begin{ack}[Acknowledgments]

This work was supported by the Deutsche Forschungsgemeinschaft (DFG, German Research Foundation) through the CRC-TR 211 'Strong-interaction matter under extreme conditions'- project number 315477589 - TRR 211. 
\end{ack}

\bibliographystyle{Harvard}
\bibliography{references}

\end{document}